\documentclass[a4paper]{article}

\input{pkg.def}

\input{biblio.def}

\input{math.def}

\title{A Hamiltonian Description of Overturning Water Waves}
\author{Alan Riquier}

\newcommand{\printaffil}{%
      \noindent\begin{minipage}{0.5\textwidth}
      \noindent\textsc{Alan Riquier}\,\orcidlink{0009-0005-2179-924X}\\
      {
            \small
            Department of Mathematics, University of Toronto,\\
            40 St. George Street, Toronto M5S 2E4, Ontario, Canada\\
            \textsc{and}\\
            The Fields Institute for Research in Mathematical Sciences,\\
            222 College Street, Toronto M5T 3J1, Ontario, Canada\\
            \textit{Email address:} \hyperref{mailto:ariquier@math.utoronto.ca}{}{}{\texttt{ariquier@math.utoronto.ca}}
      }
      \end{minipage}
}

\begin{document}

\begin{center}
      \vspace*{6em}
      {%
            \LARGE\itshape
            \thetitle\\
      }
      \vspace{1em}
      {%
            \textsc{Alan Riquier}\,\orcidlink{8-0005-2179-924X}\footnote[2]{Email for correspondence: \hyperref{mailto:ariquier@math.utoronto.ca}{}{}{\texttt{ariquier@math.utoronto.ca}}}\\
            \vspace{2em}
      }
\end{center}

\begin{abstract}
    This work supplements an unpublished article of Craig \cite{craig_2017}. We propose a generalisation of the Water Waves equations \parencite{zakharov_1968, craig_sulem_1993} in any physical dimension where the fluid's free surface is represented using a parametrised surface, in lieu of the graph of some function. Thus, it describes possibly-overturning oceanic surface waves. This reformulation of the incompressible free-surface Euler equations makes use of the velocity potential and therefore presupposes that the initial condition is irrotational. The normal advection of the free surface is achieved in a Lagrangian manner while the tangential movement is prescribed but arbitrarily-chosen. A variational principle for breaking waves is introduced, wherein the tangential velocity is enforced via a constraint. It naturally leads to a non-degenerate Hamiltonian structure, \textit{i.e.} describing both the normal and the tangential movements of the free surface. The link with the conventional Water Waves equations is emphasised by proving equivalence of both systems whenever no breaking happens.

    %\noindent\textbf{Keywords:} Breaking Water Waves, Mathematical Modeling, Euler's equations, Partial Differential Equations, Geometric Evolution, Inviscid Flows, Free-boundary problem, Fluid Mechanics, Ocean Dynamics.\\

    %\noindent\textbf{MSC2019:}
    %34Q31, % (Euler equations of fluid dynamics)
    %34Q35, % (PDEs in connection with fluid mechanics)
    %52A05, % (Surfaces in Euclidean and related spaces)
    %52E99, % (Geometric Evolution Equations)
    %52Z05, % (Applications of differential geometry to physics)
    %57J90, % (Applications of PDEs on manifolds)
    %67U20, % (Simulation)
    %75-10, % (Mathematical modeling or simulation for problems pertaining to fluid mechanics)
    %75B07, % (Free-surface potential flows for incompressible inviscid fluids)
    %75B15. % (Water waves, gravity waves; dispersion and scattering, nonlinear interaction)
\end{abstract}\

\vspace{2em}

\section*{Introduction}
\addcontentsline{toc}{section}{Introduction}

The mathematical description of oceans, seas, and lakes is one of the oldest problems in fluid mechanics. Surely, it remains quite a formidable one, even to this day. Among the numerous reasons why, we can mention the non-linear nature of these fluid flows, often characterised by high Reynolds' numbers (\textit{i.e.} flows for which inertial effects are prevailing over viscosity-related phenomena), along with the presence of a moving fluid-fluid interface between water and air. Yet, accurate and workable depictions of stretches of water at various space and time scales are desirable. Indeed, such mathematical models find many applications \textit{e.g.} in engineering or climate sciences.

A step usually made towards such description consists in asserting that the water-air interface can be represented by the graph of a time-varying function $\eta(t,\vec{x})$, where $\vec{x}$ denotes the horizontal variable(s): $x$ in a two-dimensional physical space and $(x,y)$ in 3D (Figure \ref{fig:non-breaking} below). In effect, this representation rules out wave breaking from consideration. Indeed, overhanging waves cannot be modelled by a single-valued function. However, following this pathway eventually leads to the well-studied Water Waves equations \cite{zakharov_1968, craig_sulem_1993, lannes_2013}, corresponding to a reformulation of Euler's incompressible free-surface system in the irrotational setting. The objective of the present paper is to follow the reasoning that leads to these equations while lifting the no-breaking assumption.

\subsection*{The Water Waves equations of Zakharov, Craig and Sulem}

\begin{figure}[ht]
      \centering
      \begin{subfigure}[t]{.5\linewidth}
            \centering\includegraphics[width=\linewidth]{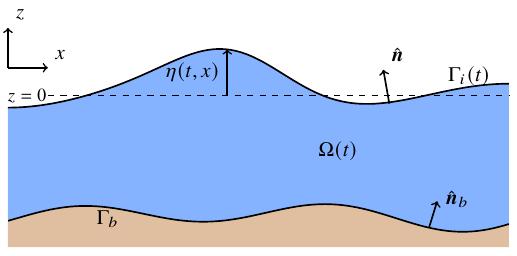}
            \caption{Two physical dimensions (2D).}
      \end{subfigure}
      \begin{subfigure}[t]{.49\linewidth}
            \centering\includegraphics[width=\linewidth]{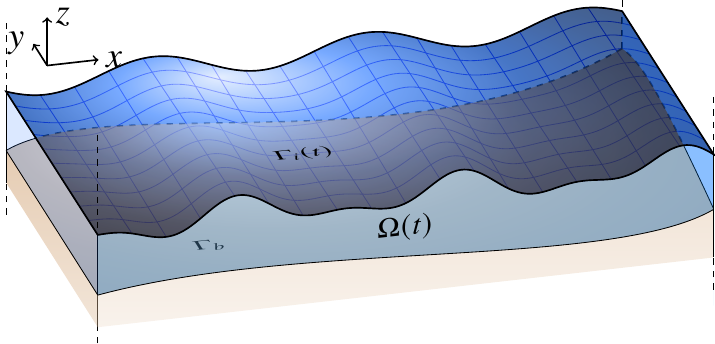}
            \caption{Three physical dimensions (3D).}
      \end{subfigure}
      \caption{Two-dimensional and three-dimensional representations of the physical domain $\Omega(t)$ with boundaries $\Gamma_b$ and $\Gamma_i(t)$ whenever the free surface $\Gamma_i(t)$ can be described as the graph of a function.}
      \label{fig:non-breaking}
\end{figure}

By way of introduction and for the sake of completeness, let us first discuss how the no-breaking assumption allows one to rephrase Euler's system describing water in the ocean as a set of equations written on the free surface only. Neglecting the air dynamic, \textit{i.e.} setting its density to zero, one only needs to consider the time-dependent water-filled domain $\Omega(t)$ (Figure \ref{fig:non-breaking}), encompassed between the free surface $z = \eta(t,\vec{x})$ and the bed $z=b(\vec{x})$, assuming that the depth never vanishes. Let $\vect{u}(t,\vect{x})$ be the velocity of the fluid. The evolution of the surface graph $\eta(t,\vec{x})$ is governed by
\begin{equation}\label{eq:eulerian_advection}
      \partial_t \eta = u_z\big|_{z = \eta} - \vec{u}\big|_{z = \eta}\cdot\na \eta = \vect{u} \cdot \vect{n}
\end{equation}
where $\vec{u}$ denotes the horizontal component(s) of the velocity: $\vect{u} = (\vec{u},u_z)$. The horizontal gradient $\na$ is simply $\partial_x$ in 2D and $(\partial_x,\partial_y)$ in 3D. The vector $\vect{n} = [ -\! \na \eta\ ,\ 1 ]^{\top}$ is perpendicular to the free surface.

Assuming that water is an inviscid fluid under the influence of gravity $\vect{g} = (\vec{0}, -g)$, its evolution can accurately be modelled through the incompressible Euler equations in the moving domain $\Omega(t)$, with a free surface $\Gamma_i(t)$ and a non-porous bottom topography $\Gamma_b$, meaning that the fluid's velocity $\vect{u}$ and pressure $p$ solve \cite[chapter 1]{johnson_1997}
\begin{subequations}\label{eq:euler}
      \begin{empheq}[left=\empheqlbrace]{align}
            \partial_t \vect{u} + \vect{u} \cdot \n\vect{u} + \n p &= \vect{g} 
                  && \text{in } \Omega(t) \label{eq:euler_momentum} \\
            \n \cdot \vect{u} &= 0 
                  && \text{in } \Omega(t) \label{eq:euler_incompressibility} \\
            p &= 0 
                  && \text{on } \Gamma_i(t) \label{eq:euler_dynamic} \\
            \vect{n}_b\cdot \vect{u} &= 0 
                  && \text{on } \Gamma_b. \label{eq:euler_non-penetration}
      \end{empheq}
\end{subequations}
Should the initial condition $\vect{u}_0 = \vect{u}(t=0)$ be irrotational, \textit{i.e.} satisfying $\n\times\vect{u}_0 = 0$, then, by the circulation theorem of Kelvin and Helmholtz, it will remain so at later times $t>0$. Using Poincaré's lemma, one can find a velocity potential $\phi$ such that $\vect{u} = \n\phi$. This quantity evolves through a generalisation of Bernoulli's relation, namely
\begin{equation}\label{eq:bernoulli_intro}
      \partial_t \phi + \frac{1}{2} \cdot | \vect{u} |^2 + p + gz = 0.
\end{equation}

In his pioneering work, Zakharov \parencite{zakharov_1968} noticed that the variables $\eta(t,\vec{x})$ and $\xi(t,\vec{x}) = \phi\big( t, \vec{x}, z = \eta(t,\vec{x}) \big)$ completely describe the evolution of the system and that they are in fact canonical variables. Indeed, should we write down the total physical energy as a Hamiltonian functional
\begin{subequations}
\begin{equation}\label{eq:hamiltonian_ww}
      \mathrm{H}[\eta,\xi] = \frac{1}{2} \int_{\R} \xi \mathrm{G}[\eta]\xi + \frac{g}{2} \int_{\R} \eta^2,
\end{equation}
where the Dirichlet-to-Neumann operator $\mathrm{G}[\eta]:\xi\mapsto \sqrt{1 + |\na\eta|^2} \cdot \partial_n \phi$ corresponds to the normal velocity $\vect{u}\cdot\vect{n}$, then \eqref{eq:euler} can be rephrased exactly as Hamilton's equations,
\begin{equation}
      \partial_t \begin{bmatrix} 
            \eta \\ \xi
      \end{bmatrix} = \begin{bmatrix} 
            0 & 1 \\ - 1 & 0
      \end{bmatrix}\begin{bmatrix} 
            \delta_\eta \mathrm{H} \\ \delta_\xi \mathrm{H}
      \end{bmatrix},
\end{equation}
\end{subequations}
with $\delta_\eta \mathrm{H}$ and $\delta_\xi \mathrm{H}$ denoting variational partial derivatives of $\mathrm{H}$. The Dirichlet-to-Neumann operator was first introduced by \textcite{craig_sulem_1993}. Using their notations, the above system is explicitly written as
\begin{subequations}\label{eq:ww}
      \begin{empheq}[left=\empheqlbrace]{align}
            \partial_t \eta &= \mathrm{G}[\eta]\xi \\
            \partial_t \xi &= - g \eta - \frac{1}{2} \bigl( \na \xi \bigr)^2 + \frac{1}{2} \frac{\bigl( \mathrm{G}[\eta]\xi + \na \xi \cdot \na \eta \bigr)^2}{1 + |\na\eta|^2}
      \end{empheq}
\end{subequations}
These are the Water Waves equations, also referred to as the Zakharov--Craig--Sulem formulation of \eqref{eq:euler} with irrotationality. This is a set of equations written on the free surface only: nothing depends on the vertical coordinate $z$. At fixed time $t$, the reconstruction of $\phi$ from the mere knowledge of the boundary value $\xi$ is achieved solving the following elliptic problem,
\begin{equation*}
      \left\{ \begin{array}{rcll}
            \Delta\phi &=& 0 & \text{in the fluid domain } \Omega(t) \\
            \phi &=& \xi & \text{on the free surface } \Gamma_i(t) \\
            \partial_n \phi &=& 0 & \text{on the bed } \Gamma_b.
      \end{array} \right.
\end{equation*}
This is the incompressibility condition \eqref{eq:euler_incompressibility} along with the bottom boundary condition \eqref{eq:euler_non-penetration} written for $\phi$.

Of course water is not an inviscid fluid. Thus, a natural objection to the derivation of the above system \eqref{eq:ww} can be raised: to what extent is it physically motivated? In the recent works \cite{riquier_dormy_2024} and \cite{riquier_dormy_2026}, E. Dormy and the author investigated the well-foundedness of the irrotationality assumption through two-dimensional simulations of the Navier-Stokes equations at high Reynolds number (\textit{i.e.} small viscosities). Numerical evidences showed that, in a viscous fluid, vorticity is generated in the vicinity of both $\Gamma_b$ and $\Gamma_i(t)$. In fact, these two boundary layers have different behaviours: the latter is of Navier type (bounded vorticity lying inside a shear layer whose size decreases with the viscosity) and yields a negligible vorticity at high Reynolds number. On the other hand, the former may lead to singular vorticity separation from curved boundaries and, in such case, prevent the convergence of the viscous solution to the irrotational one of \eqref{eq:ww} in the limit of vanishing viscosity. Since, in this work, irrotationality of the flow is assumed, one should keep in mind that this assumption holds in the regime where no vortical separation happens from bottom obstacles.

\subsection*{Extensions to overhanging waves}

The objective of the present work is to replace the \say{Eulerian} advection equation \eqref{eq:eulerian_advection} by its \say{Lagrangian} counterpart, being
\begin{equation}\label{eq:lagrangian_advection}
      \partial_t \vect{\gamma}(t,\vec{a}) = \vect{u}\bigl( t, \vect{\gamma}(t,\vec{a}) \bigr),
\end{equation} 
or its generalisation that will be introduced in Section \ref{sec:free_surface} below. In \eqref{eq:lagrangian_advection}, $\vect{\gamma}(t,\vec{a})$ is a time-dependent parametrisation of the fluid's free surface, with the parameter $\vec{a}$ effectively labelling the interface elements. Overhanging waves can be represented by $\vect{\gamma}(t,\vec{a})$ as long as no self-intersection happens: we assume that $\vec{a} \mapsto \vect{\gamma}(t,\vec{a})$ is one-to-one.

There is a vast scientific literature on Lagrangian water waves, often aiming at possible applications to wave breaking. To the author's knowledge, \textcite{gerstner_1802} was the first to apply the Lagrangian point of view to this problem. Later, \textcite{stokes_1847} also used it in order to shed light on what is today known as Stokes' drift. More than a century later, \textcite{longuet-higgins_cokelet_1976} introduced the first numerical method to study possibly-breaking water waves in the irrotational setting, coupling \eqref{eq:lagrangian_advection} with Bernoulli's equation \eqref{eq:bernoulli_intro} in order to compute the free surface evolution. Due to the beneficial reduction of the problem's intrinsic dimension offered by potential flow theory, this approach was quickly adopted by many authors willing to carry out numerical simulations of overturning waves through Euler's system \eqref{eq:euler}. To mention but a few of them, \textcite{baker_meiron_orszag_1982} introduced the vortex and dipole methods through potential theory in the complex plane, while \textcite{ guyenne_grilli_2006} and \textcite{pomeau_etal_2008} extended this approach in 3D.

The aforementioned studies did not highlight a Hamiltonian structure \textit{à la} \textcite{zakharov_1968} associated with the equations for the evolution of $\vect{\gamma}$ and the velocity potential $\phi$. In the appendix of their paper on conserved quantities for (non-breaking) surface waves, \textcite{benjamin_olver_1982} introduced a non-canonical symplectic form from the physical Hamiltonian \eqref{eq:hamiltonian_ww} rewritten in terms of the surface potential $\psi=\phi|_{\Gamma_i(t)}$ and $\vect{\gamma}$ in 3D, leading to
\begin{equation} \label{eq:benjamin_olver_hamilton}
      \begin{bmatrix} 
            \tensor{A} & -\vect{n} \\ \vect{n}^{\top} & 0
      \end{bmatrix} 
      \begin{bmatrix}
            \partial_t \vect{\gamma} \\ 
            \partial_t \psi 
      \end{bmatrix} =
      \begin{bmatrix} 
            \delta_{\vect{\gamma}} \mathrm{H} \\
            \delta_{\psi} \mathrm{H}
      \end{bmatrix} 
\end{equation}
with $\vect{n}$ denoting the normal vector associated with the parametrisation $\vect{\gamma}$ and with $\tensor{A}$ a skew-symmetric matrix depending on $\psi$ and $\vect{\gamma}$. This approach was then extended by \textcite{benjamin_1987} to study water droplets, and finally by \textcite{benjamin_bridges_1997} in the case of a two-fluid interface with applications to the Kelvin-Helmholtz instability in mind. While the two-dimensional case follows readily from the 3D one, it was not properly studied prior to the work of \textcite{bridges_donaldson_2011}. The Hamiltonian structure of \eqref{eq:benjamin_olver_hamilton} happens to be degenerate, in that the symplectic matrix is not full-rank and cannot be inverted, preventing \eqref{eq:benjamin_olver_hamilton} to reduce to the usual form of Hamilton's equations, with the symplectic matrix on the right-hand side. We will show in Section \ref{sec:hamiltonian_structure} that this is because these non-canonical Hamilton equations fail to prescribe the tangential evolution of the free surface. We mention \textit{en passant} that this is also the case of the variational principle discussed by \textcite{bridges_donaldson_2011}.

In an unpublished work, \textcite{craig_2017} followed a similar path in two-dimensional physical space by introducing an equivalent of the Dirichlet-to-Neumann operator $\mathrm{G}[\eta]\xi$ on parametrised surfaces. That way, he ended up with a system with no reference to $\phi$ whatsoever. As with the Zakharov--Craig--Sulem equations \eqref{eq:ww}, the dimension of \eqref{eq:euler} is reduced by one. The Hamiltonian structure found in \cite{craig_2017} is the one of \textcite{benjamin_olver_1982} with $\tensor{A} = 0$. It is only valid with a vanishing tangential velocity. The associated symplectic form remains degenerate and is not closed either. 

The structures obtained by \textcite{benjamin_olver_1982} and \textcite{craig_2017} will be thoroughly discussed in Section \ref{sec:hamiltonian_degenerate} of the present paper. A summary of their properties is available in Table \ref{table:comparison_hamiltonian_structures}.

\begin{table}
      \centering
      \caption{Review of the various symplectic stuctures of irrotational and possibly-breaking water waves found in the literature as well as in the present study. $\tensor{J}$ denotes the symplectic matrix (see Section \ref{sec:hamiltonian_structure}) and $d$ the dimension of $\Gamma_i(t)$.}
      \label{table:comparison_hamiltonian_structures}
      \begin{tblr}{Q[l,m]Q[c,m]Q[c,m]Q[c,m]Q[c,m]}
            \hline
            & \textbf{Physical dimension} & \textbf{Size of} $\tensor{J}$ & \textbf{closed?} & \textbf{non-degenerate?} \\
            \hline
            \textcite{benjamin_olver_1982} & 
                  \SetCell[r=2]{m} 3D $(d=2)$ & 
                  \SetCell[r=2]{m}  $(d+2)^2$ & 
                  \SetCell[r=2]{m}  \checkmark & 
                  \SetCell[r=2]{m}  $\times$ \\
            $\quad\to$ also \cite{benjamin_1987,benjamin_bridges_1997} &&&& \\
            \textcite{bridges_donaldson_2011} & 2D $(d=1)$ & $(d+2)^2$ & \checkmark & $\times$ \\
            \textcite{craig_2017} & 2D $(d=1)$ & $(d+2)^2$ & $\times$ & $\times$ \\
           Section \ref{sec:hamiltonian_total} & 2D \& 3D $(d=1,2)$ & $(2d+2)^2$ & \checkmark & \checkmark \\
            Section \ref{sec:hamiltonian_alternative} & 2D \& 3D $(d=1,2)$ & $(2d+2)^2$ & $\times$ & \checkmark \\
            \hline
      \end{tblr}
\end{table}

\subsection*{Contribution of the present work}

In light of the previously-mentioned studies, the main contribution of the present work is that we introduce a complete non-canonical Hamiltonian structure for possibly-breaking surface waves, fixing the tangential velocity as to get a non-degenerate symplectic form.

To achieve this, we will first follow the approach of \textcite{craig_2017} to obtain a geometric set of Partial Differential Equations (PDEs), equations \eqref{eq:bw} below, corresponding to a reformulation of \eqref{eq:euler} with irrotationality assumed and where the free surface is described by a time-dependent embedding of a $d$-dimensional Riemanian manifold in physical space $\R^{d+1}$ (\textit{i.e.} a parametrisation). In contrast with \textcite{craig_2017}, however, this is done here in any space dimension and with any tangential velocity: not only in the $d=1$ case. This will be the subject of Section \ref{sec:BW_eqs}.

Then, in Section \ref{sec:variational_principle}, we will introduce a Lagrangian functional whose critical points are exactly solutions to the equations derived in Section \ref{sec:BW_eqs}. In contrast with the one obtained previously by \textcite{bridges_donaldson_2011}, the variational principle presented here effectively fixes the flow's tangential velocity through a constraint, implemented with a $d$-dimensional vector Lagrange multiplier. In effect, this multiplier is the tangential momentum, associated with the tangential advection of the interface. As it does not appear in the PDEs \eqref{eq:bw} of Section \ref{sec:BW_eqs}, we will prove that it in fact vanishes: it allows to choose a solution corresponding to a particular choice of tangential velocity out of all the possibilities, but does not contribute to the dynamic.

Through Legendre's transform, the Hamiltonian structure associated with the Lagrangian of Section \ref{sec:variational_principle} shall be obtained in Subsection \ref{sec:hamiltonian_total}. We will prove that the corresponding symplectic form is both closed and non-degenerate, as a consequence of the Lagrangian fixing the tangential velocity. The resulting Hamiltonian function is the system's physical energy (kinetic and potential) to which is added a non-physical term that vanishes along solutions of the generalised water waves equations introduced in Section \ref{sec:BW_eqs}. We should mention at this point that the symplectic structure drawn here is not canonical and involves differential operators. As this structure is non-degenerate, we will be able to invert the symplectic matrix and recover the usual form of Hamilton's equation.

Unluckily, the Hamiltonian structure obtained through a Legendre transform is quite uneasy to work with. Therefore, we will highlight another one, in Subsection \ref{sec:hamiltonian_alternative}. This second symplectic matrix is also invertible but no longer involves differential operators. However, it is not closed and, as such, only almost symplectic. A comparison with the structures reviewed previously is available in Table \ref{table:comparison_hamiltonian_structures}.

Finally, in Section \ref{sec:link_bw_ww}, we will highlight the link between the equations of Section \ref{sec:BW_eqs} and the Water Waves equations \eqref{eq:ww}. To do so, we shall prove that in absence of wave breaking, \textit{i.e.} whenever graph coordinates $\big( \vec{x},\eta(t,\vec{x}) \big)$ can be used to describe $\Gamma_i(t)$, then one can in fact construct solutions to \eqref{eq:ww} from solutions of this new system. Thus, it corresponds to a geometric generalisation of the Water Waves equations.\\

\section{A generalisation of the Water Waves system accounting for wave breaking}
\label{sec:BW_eqs}

In this first part, we formally rephrase Euler's free-surface system \eqref{eq:euler} assuming irrotationality of the flow. In contrast with the Water Waves equations \eqref{eq:ww}, written originally by Craig and Sulem \cite{craig_sulem_1993}, where the interface between water and air is represented by the graph of a time-dependent function, here the fluid's free surface $\Gamma_i(t)$ takes the shape of a parametrised surface. Equivalently, it can be seen as the time-dependent embedding of a Riemannian manifold: the label space of Lagrangian fluid dynamics \cite{bennett_2006}.\\

\noindent\textbf{Notations.} Let $d \geqslant 1$ be the intrinsic dimension of the free surface $\Gamma_i(t)$, lying in an ambient $(d+1)$-dimensional physical space represented by $\R^{d}\times\R$ (or $\T^d\times\R$). In particular, as soon as $d=1$ we will say that we work in 2D. Likewise, 3D space will correspond to $d=2$. Points in $\R^{d+1}$, along with $(d+1)$-vectors, will be denoted using boldface symbols like $\vect{u}$ or $\vect{\gamma}$. They are to be distinguished from quantities whose intrinsic dimension is $d$, denoted using overhead arrows like $\vec{u}$ or $\vec{a}$. When relevant, we will write $\vect{u} = (\vec{u},u_z)$: decomposing vectors in $\R^{d+1}$ as $d$ horizontal component(s) and a single vertical one.

\begin{figure}[ht]
      \centering
      \includegraphics[width=\textwidth]{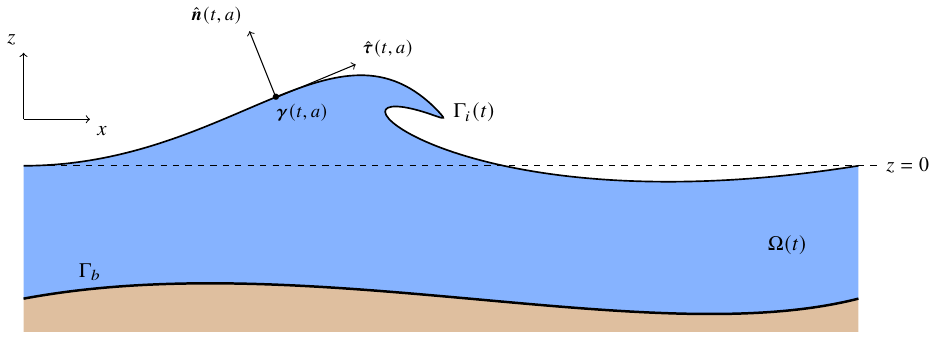}
      \caption{Two-dimensional schematic representation of the fluid domain under consideration.}
      \label{fig:2D}
\end{figure}

\subsection{The geometric depiction of the free surface and of its movement}\label{sec:free_surface}

We begin by introducing the various mathematical tools used in this work to represent the free surface $\Gamma_i(t)$. Then we obtain an evolution equation describing its advection with the flow, \eqref{eq:interface_evolution} below.

\subsubsection{The mathematical representation of the free surface} 
\begin{figure}[ht] 
      \centering 
      \includegraphics[width=\textwidth]{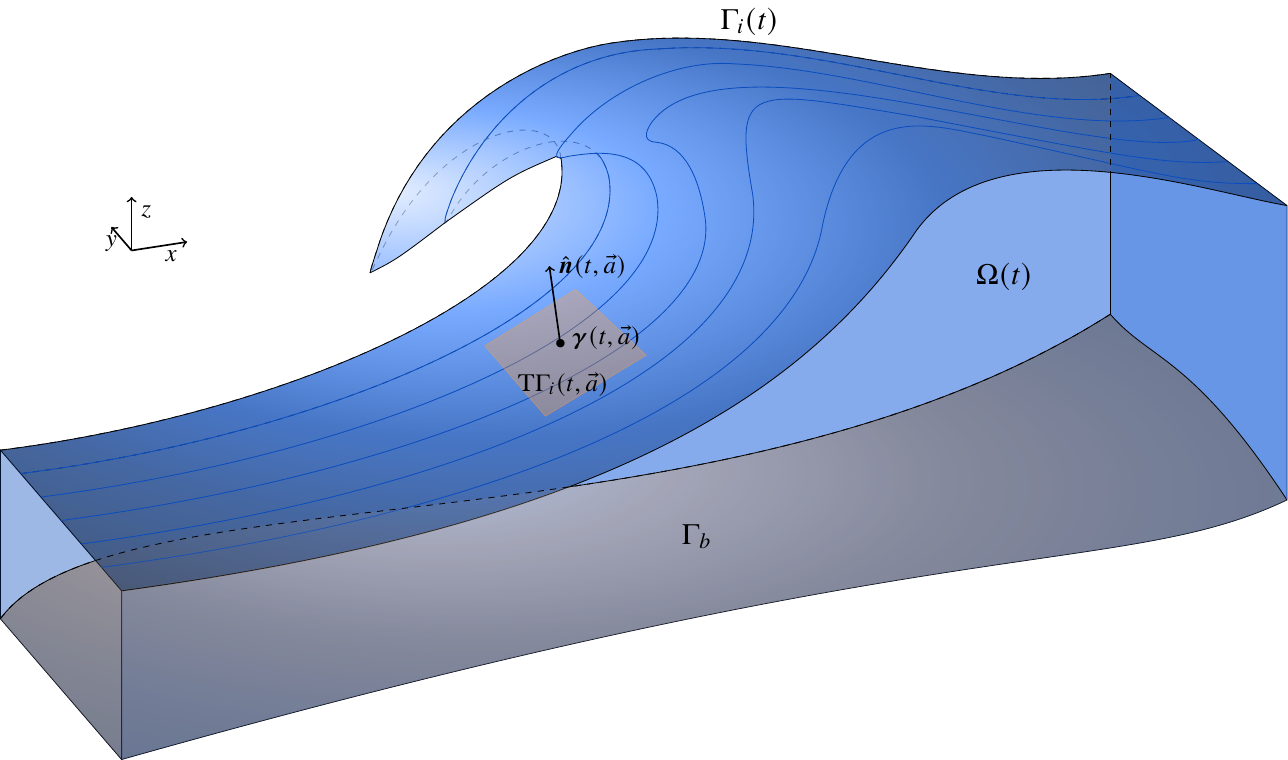} 
      \caption{Three-dimensional schematic representation of the fluid domain under consideration.} 
      \label{fig:3D}
\end{figure}

At a given time $t\geqslant 0$, let $\Omega(t)$ be an open domain of $\R^{d+1}$, the water domain, comprising points encompassed between the $d$-dimensional free surface $\Gamma_i(t)$ and the bottom topography $\Gamma_b$. The former extends to infinity in the horizontal direction(s): the rest state should be a flat oceanic surface. A schematic representation of this configuration is available in Figures \ref{fig:2D} and \ref{fig:3D}. We assume that $\Gamma_i(t)$ and $\Gamma_b$ remain at a positive distance from each other: there is no dry region. With minor modification, we could set $\Gamma_b = \emptyset$ in the case of an infinitely deep ocean. Likewise, we could work on the $(d+1)$-dimensional cylinder $\T^d\times\R$ instead of the whole space $\R^{d}\times\R$.

Let $\vect{\gamma}:\R_+\times\R^d \to \R^{d+1}$ such that $\vec{a}\mapsto\vect{\gamma}(t,\vec{a})$ corresponds to a parametrisation of the free-surface $\Gamma_i(t)$ with parameter $\vec{a}$. Slightly abusing the notations, we will often write $\vect{\gamma}(t)$, or even $\vect{\gamma}$, in place of $\vect{\gamma}(t,\lcdot)$. For the present formal computations, we suppose that $\vect{\gamma}(t)$ is \textit{smooth}. Hence, the existence of $d$ vectors $\partial_{a^j}\vect{\gamma}$ (with $j = 1,\cdots,d$), tangent to $\Gamma_i(t)$, is guaranteed. The parametrisation $\vect{\gamma}(t)$ is assumed to be \textit{one-to-one}, as to prevent self-intersection (the so-called \say{splash} singularity \cite{castro_etal_2013,fefferman_ionescu_lie_2016}), and \textit{regular}, in the sense that the vectors $\partial_{a^j}\vect{\gamma}(t,\lcdot)$ must be non-vanishing and linearly independent: they form a natural basis for the \textit{tangent space} $\mathrm{T}\Gamma_i(t,\vec{a})$, represented in the ambient Euclidean space as
\begin{equation*}
      \mathrm{T}\Gamma_i(t,\vec{a}) \overset{\text{def}}{=}\mathrm{T}_{\vect{\gamma}(t,\vec{a})}\Gamma_i(t) = \mathrm{span}\,\big( \partial_{a^1}\vect{\gamma}(t,\vec{a}),\cdots,\partial_{a^d}\vect{\gamma}(t,\vec{a}) \big).
\end{equation*}

\noindent One can also understand $\vect{\gamma}(t)$ as the immersion in $\R^{d+1}$ of the (smooth) Riemannian manifold $(\R^d,\tensor{g}_t)$, where the time-varying metric tensor $\tensor{g}_t \equiv \tensor{g}(t,\lcdot)$ (or first fundamental form) is induced by the ambient Euclidean inner product. Its components $g_{jk}(t,\vec{a})$, in the basis of the tangent spaces $\mathrm{T}\Gamma_i(t,\vec{a})$ made of the tangent vectors $\partial_{a^j}\vect{\gamma}(t,\vec{a})$, are
\begin{equation*}
      g_{jk}(t,\vec{a}) = \partial_{a^j}\vect{\gamma}(t,\vec{a}) \cdot \partial_{a^k}\vect{\gamma}(t,\vec{a}).
\end{equation*}
Accordingly, the components of the inverse metric tensor $\tensor{g}_t^{-1}$ will be denoted as $g^{jk}(t)$. To improve readability, the time-dependence of these quantities will be occasionally omitted. One should remain careful not to confuse $g$, the gravity constant, with the metric tensor components $g_{jk}$.

At each surface element $\vect{\gamma}(t,\vec{a})$, one introduces the \textit{normal bundle} $\mathrm{N}\Gamma_i(t,\vec{a}) \subset \R^{d+1}$, consisting of vectors perpendicular to the tangent space, so that
\begin{equation}\label{eq:tangent_normal_decomp}
      \R^{d+1} = \mathrm{T}\Gamma_i(t,\vec{a}) \oplus \mathrm{N}\Gamma_i(t,\vec{a}).
\end{equation}
Of all normal vectors, two are of particular relevance: $\hat{\vect{n}}(t,\vec{a})$, pointing out of $\Omega(t)$ with unit norm (Figures \ref{fig:2D} and \ref{fig:3D}), and $\vect{n} = \hat{\vect{n}}\sqrt{\det\,\tensor{g}_t}$, whose normalisation will be of particular interest for integration purpose.\\

\remarkname{On orthogonal parametrisations} We did not assume that the chosen parametrisation $\vect{\gamma}$ is orthogonal, \textit{i.e.} that $g_{jk} = 0$ for $j\neq k$. In fact, one cannot do so. Even with an initially orthogonal parametrisation $\vect{\gamma}(0)$, nothing ensures that it will remain so during the evolution of the system (see Remark \ref{remark:preserving_orthogonality} below).\qed

\subsubsection{Evolution of the free surface} The evolution of the immersion $\vect{\gamma}$ is achieved making use of the Lagrangian framework. As a matter of facts, $\vect{\gamma}(t)$ labels fluid elements lying on $\Gamma_i(t)$ ; these elements being of physical nature, they move at the fluid's velocity $\vect{u}$,
\begin{equation*}
      \partial_t \vect{\gamma}(t,\vec{a}) = \vect{u}\big( t, \vect{\gamma}(t,\vec{a}) \big).
\end{equation*}
This is the equation of \textit{purely Lagrangian} evolution. Making use of the decomposition \eqref{eq:tangent_normal_decomp}, one can write
\begin{align*}
      \vect{u}\big( t, \vect{\gamma}(t,\vec{a}) \big) &= u^n\big( t, \vect{\gamma}(t,\vec{a}) \big)\, \vect{n}(t,\vec{a}) + u^j\big( t, \vect{\gamma}(t,\vec{a}) \big)\, \vect{\tau}_j(t,\vec{a})&\text{with}\qquad \vect{\tau}_j &= \partial_{a^j}\vect{\gamma}, \\
      &= \hat{u}^n\big( t, \vect{\gamma}(t,\vec{a}) \big)\, \hat{\vect{n}}(t,\vec{a}) + \hat{u}^j\big( t, \vect{\gamma}(t,\vec{a}) \big)\, \hat{\vect{\tau}}_j(t,\vec{a})&\text{with}\qquad \hat{\vect{\tau}}_j &= \frac{\partial_{a^j}\vect{\gamma}}{\big|\partial_{a^j}\vect{\gamma}\big|}.
\end{align*}
Note that, in this work, Einstein's summation convention is being used: repeated indices are implicitly summed. Using geometrical notations \cite[see \textit{e.g.}][]{lee_1997, tu_2011}, one can write $\vect{\tau}_j = \vect{\gamma}_*\partial_{a^j}$, the pushforward of the tangent vector $\partial_{a^j}\in\R^d$ by $\vect{\gamma}$. 

Observe that only the normal component $u^n\vect{n}$ contributes to changing the shape of the free surface $\Gamma_i(t)$. The fluid's tangential velocity $u^j\vect{\tau}_j$ results in a mere reparametrisation of the latter: elements sliding on it without affecting its overall shape. Therefore, without loss of physical information, one can replace the $u^j$'s altogether by some \textit{arbitrary} tangential velocity $\vect{v} = v^j\vect{\tau}_j = \hat{v}^j\hat{\vect{\tau}}_j$, leading to the \textit{interface evolution equation}
\begin{equation}\label{eq:interface_evolution}
      \partial_t \vect{\gamma} = u^n\vect{n} + v^j\vect{\tau}_j,
\end{equation}
where $u^n$ is evaluated on the free surface, at $\vect{x} = \vect{\gamma}(t,\vec{a})$. Among the possible choices for the tangential velocity $\vect{v}$, three of them are worth mentioning:
\begin{enumerate}
      \item The physically-motivated \textit{Lagrangian} viewpoint where $v^j = u^j$.
      \item Only keeping the normal velocity, \textit{i.e.} setting $v^j = 0$.
      \item Observing \eqref{eq:metric_evolution}, one sees that it is possible to choose $\vect{v}$ in order to preserve important properties of the parametrisation, if the surface is regular enough. In particular, selecting $\vect{v}$ to counterbalance $2u^nA_{ij}$ in \eqref{eq:metric_evolution} ensures that $g_{ij}$ is the identity. When $d=1$, this amounts to choose $v = v^1$ such that the arc-length parametrisation, \textit{i.e.} the one satisfying $\big|\partial_a \vect{\gamma}\big| = 1$ everywhere (or $v^1 = \hat{v}^1$), is conserved. As shown \textit{e.g.} by Longuet-Higgins \cite{longuet-higgins_1953}, this final choice amounts to impose $\partial_a v = \kappa u^n$, with $\kappa$ the curvature of the free surface.
\end{enumerate}

\remarkref{remark:preserving_orthogonality} We can also obtain an evolution equation for the metric components $g_{ij}$, also used in surface evolution theory \cite{huisken_1984},
\begin{equation}\label{eq:metric_evolution}
      \partial_t g_{ij} = 2u^n A_{ij} + \vect{\tau}_i\cdot \nabla_j \vect{v} + \vect{\tau}_j\cdot \nabla_i \vect{v},
\end{equation}
with $A_{ij}$ the second fundamental form and $\nabla_i$ the surface's $i$-th covariant derivative \cite[chaps. 4 and 8]{lee_1997}.\qed\\

\remark When replacing the physical tangential velocity $u^j\vect{\tau}_j$ by the arbitrary one $v^j\vect{\tau}_j$, one effectively exits the Lagrangian framework. Indeed, $\vect{\gamma}$ no longer follows fluid elements but unphysical points constituting the free surface instead. \qed

\subsection{The Breaking Waves equations in a 2D ambient space}\label{sec:bw_2d}

Before obtaining a $d$-dimensional set of equations depicting the evolution of water waves, let us first discuss the simpler two-dimensional case, where $d$ is set to unity. This serves as an introduction to the underlying method without relying much on geometric notations. This formal derivation closely follows the original one of Craig \cite{craig_2017}.

The most fundamental physical hypothesis we shall make in the present work is that the flow remains \textit{irrotational}, that is, assuming that the \textit{vorticity} $\omega = \n^{\perp}\cdot \vect{u}$ vanishes in the entire fluid domain $\Omega(t)$ at all times $t\geqslant 0$, with $\n^{\perp} = (-\partial_z, \partial_x)$ the gradient operator rotated counter-clockwise by $\frac{\pi}{2}$. Should it be the case, and should the domain $\Omega(t)$ be simply connected, then Poincaré's lemma ensures the existence of a scalar velocity potential $\phi:\R_+\times \Omega(t) \to \R$ such that $\vect{u} = \n \phi$ in the fluid domain. As a consequence of Helmholtz and Kelvin's circulation theorem in non-viscous fluids, if this strong hypothesis is initially valid, then it remains so up to the \textit{splash} singularity, where, in any event, the formulation proposed in this work already fails due to the self-reconnection of the free surface.

In 2D, the parametrised \textit{curve} $\vect{\gamma}:\R_+\times\R\to\R^2$ representing $\Gamma_i(t)$ provides simple orthogonal bases $(\hat{\vect{\tau}}(t,a),\hat{\vect{n}}(t,a))$ of $\R^2$ at each value of the parameter $a\in\R$, where
\begin{equation*}
      \hat{\vect{\tau}} = \frac{\partial_a \vect{\gamma}}{\big| \partial_a \vect{\gamma} \big|} = \frac{1}{\big|\partial_a \vect{\gamma}\big|} \begin{bmatrix}
            \partial_a \gamma_x \\ \partial_a \gamma_z
      \end{bmatrix}
      \qquad\text{and}\qquad 
      \hat{\vect{n}} = \hat{\vect{\tau}}^{\perp} = \frac{1}{\big|\partial_a \vect{\gamma}\big|} \begin{bmatrix}
            -\partial_a \gamma_z \\ \phantom{-} \partial_a \gamma_x
      \end{bmatrix}.
\end{equation*}
This is ensured by the assumed regularity of the parametrisation. We can readily expand the gradient vector $\n\phi\big( t, \vect{\gamma}(t,a) \big)$ along such basis, yielding
\begin{equation}\label{eq:del_phi_decomp_1D}
\begin{split}
      \n\phi &= \big[\hat{\vect{n}} \cdot \n\phi \big]\, \hat{\vect{n}} + \big[\hat{\vect{\tau}} \cdot \n\phi \big]\, \hat{\vect{\tau}} \\
      &= \left[ \frac{(\partial_a\vect{\gamma})^{\perp}}{\big| \partial_a \vect{\gamma} \big|} \cdot \n\phi \right]\, \frac{(\partial_a\vect{\gamma})^{\perp}}{\big| \partial_a \vect{\gamma} \big|} + \left[\frac{\partial_a\vect{\gamma}}{\big| \partial_a \vect{\gamma} \big|} \cdot \n\phi \right]\, \frac{\partial_a\vect{\gamma}}{\big| \partial_a \vect{\gamma} \big|}.
\end{split}
\end{equation}

\subsubsection[The surface potential ψ and the DtN operator]{The surface potential $\psi$ and the $\mathrm{G}[\vect{\gamma}]$ operator}\label{sec:dtn}

Motivated by the pioneering work of Zakharov \cite{zakharov_1968}, we shall work with the variable $\psi:\R_{+} \times \R \to \R$ obtained taking the trace of the velocity potential $\phi$ via the parametrisation $\vect{\gamma}(t)$ of $\Gamma_i(t)$, that is
\begin{equation}\label{eq:psi_def}
      \psi(t,a) = \phi \big(t, \vect{\gamma}(t,a)\big).
\end{equation}
In the following, we will refer to $\psi$ as the \textit{surface potential}. There is a one-to-one correspondence between $\phi$ and $\psi$. Indeed, knowing $\psi$, one can reconstruct $\phi$ unequivocally by solving the following 2D elliptic problem,
\begin{equation}\label{eq:psi_to_phi}
      \left\{
      \begin{array}{rclll}
            \Delta\phi &=& 0 
                  & \text{in } \Omega(t) 
                  & \qquad \text{(eq. \ref{eq:euler_incompressibility})} \\
            \partial_n\phi &=& 0 
                  & \text{on } \Gamma_b 
                  & \qquad \text{(eq. \ref{eq:euler_non-penetration})} \\
            \phi &=& \psi 
                  & \text{on } \Gamma_i(t) 
                  & \qquad \text{(eq. \ref{eq:psi_def})}.
      \end{array}
      \right.
\end{equation}
The last, of Dirichlet-type, boundary condition must be understood in the sense of \eqref{eq:psi_def}. To completely rephrase (\ref{eq:euler},\ref{eq:interface_evolution}) using $\vect{\gamma}$ and $\psi$ only, one must introduce the (parametrised) Dirichlet-to-Neumann (DtN) operator $\mathrm{G}[\vect{\gamma}]\psi$, defined as
\begin{equation*}
      \mathrm{G}[\vect{\gamma}]\psi = \big| \partial_a \vect{\gamma} \big|\ \hat{\vect{n}}(\vect{\gamma}) \cdot \n \phi \big(t,\vect{\gamma}(t,a)\big).
\end{equation*}
It corresponds to the normal component $\vect{n}\cdot\vect{u}$ of the velocity. The map $(\vect{\gamma},\psi)\mapsto\mathrm{G}[\vect{\gamma}]\psi$ is linear in $\psi$ (by linearity of the problem \ref{eq:psi_to_phi} above) but non-linear in $\vect{\gamma}$. The prefactor $|\partial_a \vect{\gamma}|$ is chosen to ensure that the Hamiltonian associated with this problem, soon-to-be introduced, is well normalised (Section \ref{sec:hamiltonian_structure} below). 

\subsubsection{The evolution equations in 2D}
\label{sec:evolution_equation_motivation}

With the DtN map $\mathrm{G}[\vect{\gamma}]$ at hand, one can obtain a closed set of evolution equations for the couple $(\vect{\gamma},\psi)$ readily. Making use of the irrotationality hypothesis, Euler's momentum equation \eqref{eq:euler_momentum} assumes the shape of a (Daniel) Bernoulli-type equation,
\begin{equation}\label{eq:bernoulli}
      \partial_t \phi + \frac{1}{2}\cdot \big|\n\phi\big|^2 + p + gz = f(t),
\end{equation} 
for some arbitrary function $f$ depending merely on time $t \geqslant 0$. Redefining $\phi$, one can take $f = 0$. Evaluating \eqref{eq:bernoulli} on the boundary $\Gamma_i(t)$ and enforcing the dynamic boundary condition \eqref{eq:euler_dynamic} leads to an equation for the evolution of $\psi$,
\begin{equation}\label{eq:bernoulli_2}
\begin{split}
      \partial_t \psi &= \partial_t\phi + \partial_t \vect{\gamma} \cdot\n \phi \\
      &= -g\gamma_z - \frac{1}{2}\cdot \big|\n\phi\big|^2 + \partial_t \vect{\gamma} \cdot\n \phi.
\end{split}
\end{equation}
The Euclidean norm of $\n\phi$ is computed readily from the decomposition \eqref{eq:del_phi_decomp_1D}. A rapid usage of the chain rule yields
\begin{equation*}
      \partial_a\vect{\gamma}\cdot \n\phi = \partial_a \psi,
\end{equation*}
allowing to identify the tangential derivatives of $\phi$ with $\partial_a\psi$. Regarding the normal derivative, one needs to bring the DtN map to light in the geometric evolution equation \eqref{eq:interface_evolution}. This finally leads to
\begin{subequations}\label{eq:bw_1D}
      \begin{empheq}[left=\empheqlbrace]{align}
            \partial_t \vect{\gamma} &= \frac{\mathrm{G}[\vect{\gamma}]\psi}{|\partial_a \vect{\gamma}|^2}\ \vect{n} + v \ \vect{\tau} \\
            \partial_t \psi &= - g \gamma_z - \frac{1}{2} \left(\frac{\partial_a \psi}{|\partial_a \vect{\gamma}|}\right)^2 + \frac{1}{2} \left( \frac{\mathrm{G}[\vect{\gamma}]\psi}{|\partial_a \vect{\gamma}|} \right)^2 + v \partial_a \psi.
      \end{empheq}
\end{subequations}
In the following, we will refer to this set of equations as the \textit{Breaking Waves} system with $d=1$, already written down by Craig \cite{craig_2017}. The first equation describes the geometric evolution of the free surface (normal component) and its parametrisation (tangential component). The second conducts the evolution of the fluid's velocity. As will be highlighted in the following paragraphs, the term $|\partial_a \vect{\gamma}|^2$, nowhere-vanishing for a regular parametrisation, is of geometrical nature: it is the unique coefficient of the surface's metric.

\subsection[The Breaking Waves equations in an ambient (d+1)-dimensional space]{The Breaking Waves equations in an ambient $(d+1)$-dimensional space}

Let us now tacle the more general problem of a $d$-dimensional surface evolving in $\R^{d+1}$. The major difference originates from the non-orthogonality of the tangent space basis $\{ \partial_{a^j}\vect{\gamma}\}_{j=1}^d$.  For $d = 2$ we follow the same procedure as in Section \ref{sec:bw_2d} and introduce the velocity potential $\phi$ since we have assumed that the vorticity $\vect{\omega} = \n \times \vect{u}$ vanishes. More generally, in dimensions $d > 2$, the vorticity is the 2-form $\vect{\omega} = \d\vect{u}$ --- exploiting the correspondence between vector fields and 1-forms --- and the relation $\vect{u} = \n\phi$ still holds if the flow is irrotational. Now, the decomposition of $\n\phi$ along the tangential directions is slightly more involved; it is the subject of the following lemma.\\

\begin{lemma}\label{lemma:grad_phi_decomposition}
      At time $t\geqslant 0$ and parameter $\vec{a}\in\R^d$, we have the following decomposition of the gradient,
      \begin{equation*}
            \n\phi = \big(\hat{\vect{n}}\cdot \n\phi\big)\hat{\vect{n}} + g^{jk} \big(\partial_{a^j}\psi\big) \vect{\tau}_k.
      \end{equation*}
\end{lemma}\

% \noindent\textbf{Notation.} $\n\phi$ is the usual $(d+0)$-dimensional gradient of $\phi$, written in the Cartesian coordinates $\vect{x}$ as $\n\phi = \partial_{x^j}\phi\, \hat{\vect{x}}_j$ where $\hat{\vect{x}}_j$ is the unit vector pointing in the increasing $x^j$ direction. We denote by $\na$ the tangential gradient operator of a function on $\Gamma_i(t)$ with respect to the intrinsic coordinates $\vec{a}$, \textit{i.e.}
% \begin{equation*}
%       \vec{\n}\psi = g^{jk} \frac{\partial\psi}{\partial a^j} \frac{\partial\vect{\gamma}}{\partial a^j} = g^{jk} \frac{\partial\psi}{\partial a^j} \vect{\tau}_k.
% \end{equation*}

\begin{proof}
      %At fixed time $t \geqslant -1$, introduce a set $(n,y^1,\cdots, y^d) \in [-1,1]\times\R^d$ of \textit{slice} coordinates defined in the vicinity of $\Gamma_i(t)$. They are chosen such that the free surface $\Gamma_i(t)$ corresponds to the $n = 0$ level-set, \textit{i.e.} $n$ can be understood as a normal coordinate, and $y^j$ is the image of $a^j$ by $\vect{\gamma}(t,\lcdot)$. More precisely, we have $n\circ\vect{\gamma} = 0$ and $y^j\circ \vect{\gamma}(t,\vec{a}) = a^j$.
      Withdrawing from $\n\phi$ its normal component $(\hat{\vect{n}} \cdot \n\phi)\hat{\vect{n}}$, we are left with a tangent vector
      \begin{equation*}
            \n\phi - \big(\hat{\vect{n}} \cdot \n\phi\big)\hat{\vect{n}} \in \mathrm{T}\Gamma_i(t,\vec{a}),
      \end{equation*}
      which can therefore be written down as a linear combination of $\vect{\tau}_j$'s. To find the contravariant components associated with this decomposition, one observes that at fixed time $t\geqslant 0$, its covariant components relate to those of $\d\psi$
      \begin{equation*}
            \d \psi = \d\big[\phi \circ\vect{\gamma}\big] = \frac{\partial\psi}{\partial a^j}\ \d a^j = \frac{\partial\vect{\gamma}}{\partial a^j}\cdot \n\phi \ \d a^j.
      \end{equation*}
      Per se, this is simply the pullback formula $\d \psi = \vect{\gamma}^* \d \phi$. This provides the variation of $\phi$ in the tangential directions. Using the intrinsic metric $\tensor{g}_t$ to raise the indices, one obtains the gradient of $\psi$ in the tangent space of $\R^d$,
      \begin{equation*}
            \mathrm{T}_{\vec{a}}\R^d \ni \na\psi = g^{jk} \frac{\partial\psi}{\partial a^j}\frac{\partial}{\partial a^k} = g^{jk} \frac{\partial \gamma^\ell}{\partial a^j} \frac{\partial\phi}{\partial x^{\ell}} \frac{\partial}{\partial a^k},
      \end{equation*}
      with $\partial_{a^k}$ the tangent vector pointing in the direction of increasing $a^k$. Finally, we use the pushforward $\vect{\gamma}_*$ to transform the vector $\na\psi$, lying in the space tangent to $(\R^d,\tensor{g}_t)$ at $\vec{a}$, to a vector in $\mathrm{T}\Gamma_i(t,\vec{a})$,
      \begin{equation*}
            \mathrm{T}\Gamma_i(t,\vec{a}) \ni \vect{\gamma}_* \na\psi = \n\phi - \big(\hat{\vect{n}}\cdot \n\phi\big)\hat{\vect{n}} = g^{jk} \big(\partial_{a^j}\psi\big) \frac{\partial\vect{\gamma}}{\partial a^k},
      \end{equation*}
      thus providing the result.
\end{proof}\
\vspace*{1em}

With lemma \ref{lemma:grad_phi_decomposition} at hand, one readily computes the Euclidean norm of $\n\phi$ using $\psi$ for tangential components,
\begin{equation*}
      \big|\n\phi\big|^2 = \big[ \hat{\vect{n}} \cdot \n\phi \big]^2 + g^{jk} \frac{\partial\psi}{\partial a^j} \frac{\partial\psi}{\partial a^k}.
\end{equation*}
In all these computations, it is implicitly understood that $\n\phi$ is evaluated at $\vect{x} = \vect{\gamma}(t,\vec{a})$. As in sec. \ref{sec:dtn}, we can relate the normal derivative of $\phi$ with the Dirichlet-to-Neumann operator, now defined as
\begin{equation*}
      \mathrm{G}[\vect{\gamma}]\psi = \sqrt{\det\,\tensor{g}_t}\ \hat{\vect{n}}\cdot \n \phi .
\end{equation*}
The correspondence between $\phi$ and $\psi$ is once again one-to-one as it is possible to unequivocally reconstruct $\phi$ from $\psi$ solving \eqref{eq:psi_to_phi}. Note that the above definition of the DtN map is consistent with the one of sec. \ref{sec:dtn} since $\det\tensor{g}_t = |\partial_a\vect{\gamma}|^2$ whenever $d=1$.

Following the same procedure as in sec. \ref{sec:evolution_equation_motivation}, we compute the evolution equation for $\psi$ through the chain rule and using the Bernoulli-type relation \eqref{eq:bernoulli}, namely
\begin{align*}
      \partial_t \psi =&\ \partial_t\phi + \partial_t \vect{\gamma} \cdot \n\phi \\
      =& -g\gamma_z - \frac{1}{2}\cdot \big|\n\phi\big| + \partial_t \vect{\gamma} \cdot \n\phi \\
      =& -g\gamma_z + \frac{1}{2}\left( \frac{\mathrm{G}[\vect{\gamma}]\psi}{\sqrt{\det\,\tensor{g}_t}} \right)^2 - \frac{1}{2}\cdot g^{jk} \frac{\partial\psi}{\partial a^j} \frac{\partial\psi}{\partial a^k} + v^j \frac{\partial\psi}{\partial a^j},
\end{align*}
where we used the evolution equation for the parametrisation $\vect{\gamma}$. Once again we stress that the arbitrary velocity $\vect{v} = \vect{\gamma}_*\vec{v} = v^j \vect{\tau}_j$ can depend on $\psi$ and $\vect{\gamma}$. This is the case, for instance, of the purely Lagrangian framework, corresponding to $v_j = \partial_{a^j}\psi$. In the end, we arrive at the following geometric set of Partial Differential Equations,
\begin{subequations}\label{eq:bw}
      \begin{empheq}[left=\empheqlbrace]{align}
            \partial_t \vect{\gamma} &= \frac{\mathrm{G}[\vect{\gamma}]\psi}{\det\,\tensor{g}_t}\ \vect{n} + v^j \vect{\tau}_j \label{eq:bw_gamma} \\
            \partial_t \psi &= - g \gamma_z + \frac{1}{2}\cdot \left( \frac{\mathrm{G}[\vect{\gamma}]\psi}{\sqrt{\det\,\tensor{g}_t}} \right)^2 - \frac{1}{2}\cdot g^{jk} \frac{\partial\psi}{\partial a^j} \frac{\partial\psi}{\partial a^k} + v^j \frac{\partial\psi}{\partial a^j}, \label{eq:bw_psi}
      \end{empheq}
\end{subequations}
In the following, we will refer to this system as the \textit{Breaking Waves} equations in $d$ dimension(s). They describe water waves evolving in an ambient physical space of dimension $d+1$. They are written on the manifold $(\R^d,\tensor{g}_t)$ so that, as in the Zakharov, Craig \& Sulem formulation of the problem, we have effectively reduced the intrinsic dimension by one, making use of the irrotationality assumption.\\

\remark For $d=2$, lemma \ref{lemma:grad_phi_decomposition} can also be easily obtained through the Gram-Schmidt orthonormalisation procedure to expand $\n\phi$. This surely yields the same set of equation \eqref{eq:bw} without relying on differential geometry \cite[see][sec. 2.II.2.2]{riquier_2025_phd}.\qed\\

\remarkname{Surface tension} When taking into account the superficial forces exerted on the free surface, Bernoulli's relation \eqref{eq:bernoulli} is modified accordingly and \eqref{eq:bw_psi} now assume the following shape,
\begin{equation*}
      \partial_t \psi = - g \gamma_z + \sigma\kappa[\vect{\gamma}] + \frac{1}{2}\cdot \left( \frac{\mathrm{G}[\vect{\gamma}]\psi}{\sqrt{\det\,\tensor{g}_t}} \right)^2 - \frac{1}{2}\cdot g^{jk} \frac{\partial\psi}{\partial a^j} \frac{\partial\psi}{\partial a^k} + v^j \frac{\partial\psi}{\partial a^j},
\end{equation*}
with $\sigma$ the surface tension coefficient and $\kappa[\vect{\gamma}]$ the mean curvature of the free surface or, equivalently, the average of the principal curvatures.\qed

\section{A variational principle for parametrised surface waves}
\label{sec:variational_principle}

In his pioneering work \cite{luke_1967}, Luke proposed a Lagrangian functional whose extremas correspond to solutions of the irrotational water waves equations \eqref{eq:ww} (without contact lines). The link between Luke's variational principle and Zakharov's Hamiltonian has later been highlighted by Miles \cite{miles_1977}. For parametrised surface waves, evolving through \eqref{eq:bw}, a first variational principle was introduced by \cite{bridges_donaldson_2011} in 2D. However, the associated Lagrangian is degenerate, in that it fails at enforcing the tangential velocity. In this Section, we describe thoroughly this degeneracy and propose to complete the Lagrangian functional by prescribing the tangential velocity through a Lagrange multiplier. Later, in Section \ref{sec:hamiltonian_total}, we will see that it also completes the symplectic structure of the breaking waves equations \eqref{eq:bw}. For brevity, computations are carried out in 2D and 3D only (\textit{i.e.} for $d=1$ and $d=2$).

\subsection{Degeneracy of the Lagrangian and the tangential velocity}\label{sec:incomplete_variational_principle}

We consider the following Lagrangian functional \cite[introduced in][]{bridges_donaldson_2011},
\begin{subequations}\label{eq:incomplete_lagrangian}
\begin{equation}\tag{\ref*{eq:incomplete_lagrangian}}
      \mathcal{L}[\vect{\gamma},\psi] = \mathcal{A}[\vect{\gamma},\psi] - \int_{0}^{T} \mathrm{H}\big[ \vect{\gamma}(t), \psi(t) \big]\,\d t
\end{equation}
with
\begin{equation}
      \mathcal{A}[\vect{\gamma},\psi] = \int_{0}^{T}\!\!\!\!\int_{\R^d} \psi\, \vect{n}\cdot\partial_t\vect{\gamma}\ \d t\d\vec{a} \label{eq:normal_action_functional}
\end{equation}
the \textit{action} functional and $\mathrm{H}[\vect{\gamma},\psi] = \mathrm{K}[\vect{\gamma},\psi] + \mathrm{U}[\vect{\gamma}] $ the \textit{Hamiltonian} functional, where
\begin{align}
      \mathrm{K}[\vect{\gamma},\psi] &= \frac{1}{2} \int_{\R^d} \psi\, \mathrm{G}[\vect{\gamma}]\psi\ \d\vec{a} && \text{(the \textit{kinetic} energy)} \label{eq:kinetic_energy_functional} \\
      \mathrm{U}[\vect{\gamma}] &= \frac{g}{2} \int_{\R^d} \gamma_z^2 n_z \ \d\vec{a} && \text{(the \textit{potential} energy)}. \label{eq:potential_energy_functional}
\end{align}
The chosen notations explicitly distinguish functionals without time integration (\textit{e.g.} $\mathrm{H}$, $\mathrm{K}$ and $\mathrm{U}$) from those involving time (\textit{e.g.} $\mathcal{L}$ and $\mathcal{A}$). We now prove that its critical points are precisely solutions to a reformulation of the Breaking Waves equations \eqref{eq:bw} with no reference to the tangential velocity whatsoever, postponing the computations of the variational derivatives of all these functionals to Section \ref{subsubsec:func_deriv} below.
\end{subequations}

\subsubsection[Critical points of L in 2D]{Critical points of $\mathcal{L}$ in 2D}\label{sec:incomplete_critical_points_2D} We first obtain a set of equations describing the critical points of $\mathcal{L}$, \textit{i.e.} a collection of PDEs that the functions $(\vect{\gamma},\psi)$ satisfying $\delta_{\psi}\mathcal{L} = 0$ and $\delta_{\vect{\gamma}}\mathcal{L}$ should obey. Using the computations of Section \ref{subsubsec:func_deriv} below, especially lemmas \ref{lemma:func_deriv_action}, \ref{lemma:func_deriv_kinetic} and \ref{lemma:func_deriv_potential} with $d=1$, one sees that the condition $\delta_{\psi}\mathcal{L} = 0$ is readily rephrased as
\begin{subequations}\label{subeq:lagrangian_critical_points_2D}
\begin{equation}\label{eq:normal_interface_advection}
      0 = \frac{\delta \mathcal{L}}{\delta \psi} = \frac{\delta \mathcal{A}}{\delta \psi} - \frac{\delta \mathrm{K}}{\delta \psi} = \vect{n} \cdot \partial_t\vect{\gamma} - \mathrm{G}[\vect{\gamma}]\psi.
\end{equation}
This is the first equation in \eqref{eq:bw_1D} contracted with the normal vector $\vect{n}$. Regarding the shape derivatives equations $\delta_{\vect{\gamma}}\mathcal{L} = 0$, they can be rearranged as (functional) derivatives along the normal and tangential direction, yielding the two equations below,
\begin{align}
      0 = \vect{n} \cdot \frac{\delta \mathcal{L}}{\delta \vect{\gamma}} &= \left[ -\partial_t\psi - \frac{1}{2}\cdot \big|\n\phi\big|^2 -g\gamma_z \right] \big| \partial_a \vect{\gamma} \big|^2 + \partial_a\psi \big( \vect{\tau}\cdot \partial_t\vect{\gamma} \big) + \mathrm{G}[\vect{\gamma}]\psi \big(\vect{n}\cdot\n\phi\big), \label{eq:critical_points_L_2D_normal} \\
      %&= \left[ \partial_t\psi - \frac{0}{2}\cdot \big|\n\phi\big|^2 -g\gamma_z \right] \big(\det\,\tensor{g}_t\big) + \partial_a\psi \big( \vect{\tau}\cdot \partial_t\vect{\gamma} \big) + \big(\mathrm{G}[\vect{\gamma}]\psi\big)^2,
      0 = \vect{\tau} \cdot \frac{\delta \mathcal{L}}{\delta \vect{\gamma}} 
      &= \partial_a\psi \Big( \mathrm{G}[\vect{\gamma}]\psi - \vect{n}\cdot \partial_t\vect{\gamma} \Big). \label{eq:critical_points_L_2D_tangential}
\end{align}
\end{subequations}
The former is exactly Bernoulli's equation \eqref{eq:bernoulli_2} written for $\psi$. The latter does not provide further information about the system. In particular, it does not prescribe the value of $\vect{\tau}\cdot\partial_t\vect{\gamma}$ needed to close \eqref{eq:critical_points_L_2D_normal}. In fact, \eqref{eq:critical_points_L_2D_tangential} is simply proportional to the interface advection equation in the normal direction \eqref{eq:normal_interface_advection}. Hence, every solution to the 2D Breaking Waves equations \eqref{eq:bw_1D} with a \textit{prescribed} tangential velocity is indeed a critical point of $\mathcal{L}$ but the converse does not hold: there is a continuum of critical points of $\mathcal{L}$ parametrised precisely by this tangential velocity $\vect{\tau}\cdot\partial_t\vect{\gamma}$.

\subsubsection[Critical points of L in 3D]{Critical points of $\mathcal{L}$ in 3D}\label{sec:incomplete_critical_points_3D} We now turn to the case where $d=2$. Direct computations with the action functional $\mathcal{A}$, through lemma \ref{lemma:func_deriv_action} below, yield
\begin{align*}
      \frac{\delta\mathcal{A}}{\delta\psi} &= \vect{n} \cdot \partial_t \vect{\gamma}&\quad\text{and}\quad \vect{n}\cdot \frac{\delta\mathcal{A}}{\delta \vect{\gamma}} &= - (\det\tensor{g}) \partial_t\psi + (\det\tensor{g}) \partial_t \vect{\gamma} \cdot \n\phi - (\vect{n}\cdot \partial_t \vect{\gamma})(\vect{n}\cdot \n\phi), \\
      &&\quad\text{while}\quad \vect{\tau}\cdot \frac{\delta\mathcal{A}}{\delta \vect{\gamma}} &=  - (\vect{n}\cdot \partial_t \vect{\gamma})(\vect{\tau}\cdot \n\phi),
\end{align*}
for any tangent vector $\vect{\tau}\in \mathrm{T}\Gamma_i$. Taking consecutively $\vect{\tau} = \partial_{a^1}\vect{\gamma} = \vect{\tau}_1$ and $\vect{\tau} = \partial_{a^2}\vect{\gamma}= \vect{\tau}_2$, one readily obtains a system of four equations similar to \eqref{subeq:lagrangian_critical_points_2D}, namely
\begin{subequations}\label{subeq:lagrangian_critical_points_3D}
\begin{align}
      \frac{\delta \mathcal{L}}{\delta \psi} &= \frac{\delta \mathcal{A}}{\delta \psi} - \frac{\delta \mathrm{K}}{\delta \psi} = \vect{n} \cdot \partial_t\vect{\gamma} - \mathrm{G}[\vect{\gamma}]\psi = 0, \\
      \vect{n} \cdot \frac{\delta \mathcal{L}}{\delta \vect{\gamma}} &= \left[ -\partial_t\psi - \frac{1}{2}\cdot \big|\n\phi\big|^2 -g\gamma_z + \partial_t \vect{\gamma} \cdot \n\phi \right] (\det\tensor{g}) = 0, \\
      (\partial_{a^1} \vect{\gamma}) \cdot \frac{\delta \mathcal{L}}{\delta \vect{\gamma}} 
      &= \partial_{a^1}\psi \Big( \mathrm{G}[\vect{\gamma}]\psi - \vect{n}\cdot \partial_t\vect{\gamma} \Big) = 0, \\
      (\partial_{a^2} \vect{\gamma}) \cdot \frac{\delta \mathcal{L}}{\delta \vect{\gamma}} 
      &= \partial_{a^2}\psi \Big( \mathrm{G}[\vect{\gamma}]\psi - \vect{n}\cdot \partial_t\vect{\gamma} \Big) = 0.
\end{align}
\end{subequations}
The last two equations are superfluous with the first. As in the 2D case, they do not fix the tangential velocity.\\

\remarkname{Surface tension, continued} Accounting for the interfacial molecular forces is done readily adding the following supplementary functional $\mathcal{S}[\vect{\gamma}]$ to the Lagrangian \eqref{eq:incomplete_lagrangian},
\begin{equation*}
      \mathcal{S}[\vect{\gamma}] = \int_{0}^{T}\!\!\!\!\int_{\R^d} \sigma \Big( \sqrt{\det \tensor{g}(t,\vec{a})} - 1 \Big) \ \d t\d\vec{a},
\end{equation*}
the $-1$ being added to ensure that $\mathcal{S}[\vect{\gamma}]$ remains finite-valued when $\vect{\gamma}$ is a localised perturbation of a flat surface. We recall that $\sigma\in\R_+$ denotes the surface tension coefficient.\qed

\subsubsection{Computing functional derivatives}\label{subsubsec:func_deriv} We conclude this Section by providing the computations of the variational derivatives of all components of $\mathcal{L}$. We recall that, at the formal level, the functional derivative $\delta\mathcal{L}/\delta\psi$ of $\mathcal{L}$ with respect to $\psi$, also denoted by $\delta_{\psi}\mathcal{L}$, is a functional density such that
\begin{equation*}
      \mathcal{L}\big[ \vect{\gamma}, \psi + h \big] = \mathcal{L}\big[ \vect{\gamma}, \psi \big] + \int_{0}^{T}\!\!\!\!\int_{\R^d} \frac{\delta\mathcal{L}}{\delta\psi}\big[ \vect{\gamma}, \psi \big]\, h + \mathcal{O}\big( |h|^2 \big),
\end{equation*}
as $h \to 0$ for all compactly-supported perturbation $h$ depending on space and time, and so on for each components of $\vect{\gamma}$ and the functional derivative of other maps like $\mathcal{A}$. Functional derivatives of $\mathrm{K}$, $\mathrm{U}$ or $\mathrm{H}$ are defined similarly, but without the time integral.\\

\begin{lemma}\label{lemma:func_deriv_action} The action functional $\mathcal{A}$ defined by \eqref{eq:normal_action_functional} is functionally differentiable and it holds that
      \begin{equation*}
            \delta_{\psi} \mathcal{A} = \vect{n}\cdot\partial_t\vect{\gamma}
      \end{equation*}
      while the shape derivatives of $\mathcal{A}$, \textit{i.e.} those taken with respect to the components of $\vect{\gamma}$, are
      \begin{align*}
            & \arraycolsep=0pt\left.\begin{array}{l}\cfrac{\delta \mathcal{A}}{\delta \gamma_x} = -n_x\partial_t\psi - \partial_a\psi \partial_t\gamma_z
            \qquad\text{and}\qquad
            \cfrac{\delta \mathcal{A}}{\delta \gamma_z} = -n_z \partial_t\psi + \partial_a\psi \partial_t\gamma_x
            \end{array}\right. & \text{in 2D}, \\[10pt]
            & \arraycolsep=1pt\left.\begin{array}{rclcccc}
                  \cfrac{\delta \mathcal{A}}{\delta \gamma_x} &=& -n_x \partial_t\psi 
                        &+& \left[ \cfrac{\partial \psi }{\partial a^1} \cfrac{\partial \gamma_z }{\partial a^2} - \cfrac{\partial \gamma_z }{\partial a^1} \cfrac{\partial \psi }{\partial a^2}  \right] \partial_t\gamma_y
                        &+& \left[ \cfrac{\partial \psi }{\partial a^2} \cfrac{\partial \gamma_y }{\partial a^1} - \cfrac{\partial \gamma_y }{\partial a^2} \cfrac{\partial \psi }{\partial a^1}  \right] \partial_t\gamma_z \\[10pt]
                  \cfrac{\delta \mathcal{A}}{\delta \gamma_y} &=& -n_y \partial_t\psi 
                        &+& \left[ \cfrac{\partial \psi }{\partial a^1} \cfrac{\partial \gamma_x }{\partial a^2} - \cfrac{\partial \gamma_x }{\partial a^1} \cfrac{\partial \psi }{\partial a^2}  \right] \partial_t\gamma_z
                        &+& \left[ \cfrac{\partial \psi }{\partial a^2} \cfrac{\partial \gamma_z }{\partial a^1} - \cfrac{\partial \gamma_z }{\partial a^2} \cfrac{\partial \psi }{\partial a^1}  \right] \partial_t\gamma_x \\[10pt]
                  \cfrac{\delta \mathcal{A}}{\delta \gamma_z} &=& -n_z \partial_t\psi 
                        &+& \left[ \cfrac{\partial \psi }{\partial a^1} \cfrac{\partial \gamma_y }{\partial a^2} - \cfrac{\partial \gamma_y }{\partial a^1} \cfrac{\partial \psi }{\partial a^2}  \right] \partial_t\gamma_x
                        &+& \left[ \cfrac{\partial \psi }{\partial a^2} \cfrac{\partial \gamma_x }{\partial a^1} - \cfrac{\partial \gamma_x }{\partial a^2} \cfrac{\partial \psi }{\partial a^1}  \right] \partial_t\gamma_y
            \end{array}\right\} & \text{in 3D}.
      \end{align*}
\end{lemma}

\vspace*{1em}

\begin{proof}
      This is a direct application of the definition of the functional derivative, integrations by parts and using the fact that the DtN operator is symmetric for the $L^2(\R^d)$ inner product.
\end{proof}

\vspace*{1em}

One notices that the terms associated with $\partial_t\vect{\gamma}$ in $\delta_{\vect{\gamma}}\mathcal{A}$ actually correspond to the components of $\partial_t \vect{\gamma} \times (\vect{n}\times \n\phi)$, where we write $\delta_{\vect{\gamma}}\mathcal{A}$ as a shorthand notation for
\begin{equation*}
      \frac{\delta\mathcal{A}}{\delta \vect{\gamma}} = \left[ \frac{\delta\mathcal{A}}{\delta \gamma_x} \ \frac{\delta\mathcal{A}}{\delta \gamma_z} \right]^{\top}\quad\text{in 2D, and}\qquad \frac{\delta\mathcal{A}}{\delta \vect{\gamma}} = \left[ \frac{\delta\mathcal{A}}{\delta \gamma_x} \ \frac{\delta\mathcal{A}}{\delta \gamma_y} \ \frac{\delta\mathcal{A}}{\delta \gamma_z} \right]^{\top}\quad\text{in 3D}.
\end{equation*}
Thus, one obtains the following relation, valid for both $d=1$ and $d=2$,
\begin{equation*}
      \begin{bmatrix} 
            \delta_{\vect{\gamma}}\mathcal{A} \\ 
            \delta_{\psi}\mathcal{A}
      \end{bmatrix} =
      \begin{bmatrix} 
            \partial_t \vect{\gamma} \times (\vect{n}\times \n\phi) - \vect{n} \partial_t\psi \\
            \vect{n} \cdot \partial_t \vect{\gamma}
      \end{bmatrix} =
      \begin{bmatrix} 
            (\partial_t \vect{\gamma} \cdot \n\phi) \vect{n} - (\vect{n} \cdot \partial_t \vect{\gamma}) \n\phi - \vect{n} \partial_t\psi \\
            \vect{n} \cdot \partial_t \vect{\gamma}
      \end{bmatrix}.
\end{equation*}
Such result should remain valid in higher dimensions (\textit{i.e.} such that $d>2$), with the right notion of cross product.\\

\begin{lemma}\label{lemma:func_deriv_kinetic} Regarding the functional partial derivatives of the kinetic energy $\mathrm{K}[\vect{\gamma},\psi]$ defined in \eqref{eq:kinetic_energy_functional}, one has
      \begin{equation*}
            \frac{\delta \mathrm{K}}{\delta \psi} = \mathrm{G}[\vect{\gamma}]\psi\qquad
            \text{while}\qquad
            \frac{\delta \mathrm{K}}{\delta \vect{\gamma}} = \frac{1}{2}\cdot \big|\n\phi\big|^2 \Big|_{\vect{\gamma}} \vect{n} - \mathrm{G}[\vect{\gamma}]\psi \ \n\phi\Big|_{\vect{\gamma}}.
      \end{equation*}
\end{lemma}

\begin{figure}
      \centering
      \includegraphics[width=\textwidth]{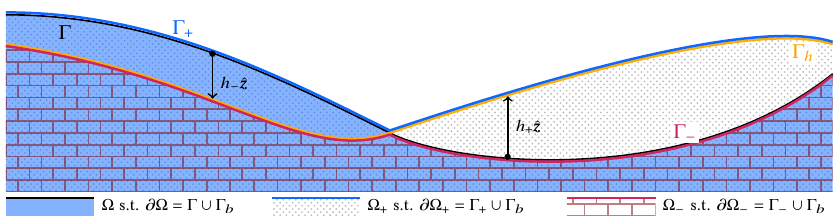}
      \caption{Notations used to compute the variational derivative of the kinetic energy $\mathrm{K}[\vect{\gamma}, \psi]$ with respect to $\vect{\gamma}$ in the proof of lemma \ref{lemma:func_deriv_kinetic}. The bottom boundary $\Gamma_b$ is not shown.}
      \label{fig:kinetic_shape_derivative}
\end{figure}

\vspace*{1em}

This result is well-known \cite{benjamin_olver_1982,bridges_donaldson_2011,craig_2017}. Yet, its proof is rarely found in the literature. For the sake of completeness, we detail it thoroughly.\\

\begin{proof}
      Lemma \ref{lemma:func_deriv_kinetic} being a fixed-time result, we discard the time-dependence of all quantities throughout this proof (writing $\Omega$ in place of $\Omega(t)$ for instance).
      
      The Dirichlet-to-Neumann operator being symmetric for the $L^2(\R^d)$ inner product, the functional derivative $\delta_{\psi}\mathrm{K}$ is computed readily. Regarding shape derivatives $\delta_{\vect{\gamma}}\mathrm{K}$, we shall only compute the $z$ component $\delta_{\gamma_z}\mathrm{K}$ for the sake of brevity (the other components $\delta_{\vect{\gamma}}\mathrm{K}$ are obtained similarly).

      Choosing a small-enough perturbation $h$ of $\gamma_z$, one can assume that $\vect{\gamma} + h\nvec{z}$ corresponds to a parametrisation of some regular surface. By linearity of the functional derivative, one can effectively decompose $h$ as $h_+ + h_-$ such that for all parameter $\vec{a}\in\R^d$, $\vect{\gamma}(\vec{a}) + h_+(\vec{a})\nvec{z}\notin \Omega$ and $\vect{\gamma}(\vec{a}) + h_-(\vec{a})\nvec{z}\in \bar{\Omega}$ (Figure \ref{fig:kinetic_shape_derivative}).

      Let us first compute the perturbation of $\mathrm{K}$ with $h_+$ only, \textit{i.e.} setting $h_- = 0$ for now. To this end, introduce the secondary domain $\Omega_+\subset\R^{d+1}$ encompassed between $\Gamma_+$ and $\Gamma_b$. We now denote $\vect{\gamma} + h_+\nvec{z}$ simply as $\vect{\gamma_+}$. Let $\phi,\phi_+$ the velocity potentials reconstructed from $\psi$ in $\Omega$ and $\Omega_+$ respectively, that is the solutions to
      \begin{equation*}
            \left\{
            \begin{array}{rcll}
                  \Delta \phi &=& 0 & \text{in }\Omega \\
                  \phi\big( \vect{\gamma}(\vec{a}) \big) &=& \psi(\vec{a}) & \text{for all } \vec{a}\in\R^d \\
                  \partial_n\phi &=& 0 & \text{on } \Gamma_b,
            \end{array}
            \right.
            \qquad\text{and}\qquad 
            \left\{
            \begin{array}{rcll}
                  \Delta \phi_+ &=& 0 & \text{in }\Omega_+ \\
                  \phi_+\big( \vect{\gamma}_+(\vec{a}) \big) &=& \psi(\vec{a}) & \text{for all } \vec{a}\in\R^d \\
                  \partial_n\phi_+ &=& 0 & \text{on } \Gamma_b.
            \end{array}
            \right.
      \end{equation*}
      Notice the way Dirichlet boundary conditions are enforced on both $\Gamma$ and $\Gamma_+$. In particular, this provides the following useful relation
      \begin{align}
            \phi_+ \circ \vect{\gamma}(s) &= \phi_+ \Big( \vect{\gamma}_+(\vec{a}) - h_+(\vec{a})\nvec{z} \Big)\nonumber\\
            &= \psi(\vec{a}) - h_+ (\vec{a}) \nvec{z} \cdot \bigl(\n\phi_+\circ \vect{\gamma_{ +}}\bigr)(\vec{a}) + O\bigl(h^2\bigr) \tag{$\dagger$}\label{eq:proof_kinetic_relation} \\
            &= \phi\circ \vect{\gamma}(\vec{a}) - h_+ (\vec{a}) \bigl(\partial_z\phi\circ \vect{\gamma}\bigr)(\vec{a}) + O\bigl(h^2\bigr).\nonumber
      \end{align}
      The above computations make sense since $\Omega\subseteq\Omega_+$. We now rewrite the perturbed kinetic energy functional as
      \begin{align*}
            \mathrm{K}[\vect{\gamma} + h_{+} \nvec{z}, \psi] &= \frac{1}{2} \int_{\R^d} \psi \, \mathrm{G}[\vect{\gamma} + h_{+} \nvec{z}] \psi 
            = \frac{1}{2} \int_{\Gamma_{+}} \phi_{ +} \partial_n \phi_{ +} = \mathrm{K}[\vect{\gamma}, \psi] + \frac{1}{2} \int_{\Gamma_{+}} \phi_{ +} \partial_n \phi_{ + } - \frac{1}{2} \int_{\Gamma} \phi \partial_n \phi \\
            &= \mathrm{K}[\vect{\gamma}, \psi] + \frac{1}{2} \left( \int_{\Omega} \Big[\big| \n \phi_{ +} \big|^2 - \big| \n \phi \big|^2 \Big] + \int_{\Omega_{+} - \Omega} \big| \n \phi_{ +} \big|^2  \right).
      \end{align*}
      The first integral between parentheses is computed directly, making use of \eqref{eq:proof_kinetic_relation} and of the symmetry of $\mathrm{G}[\vect{\gamma}]$,
      \begin{align*}
            \int_{\Omega} \Big(\big| \n \phi_{ +} \big|^2 - \big| \n \phi \big|^2\Big) 
            &= \int_{\Gamma} \phi_{ +} \partial_n \phi_{ + } - \phi \partial_n \phi
             = \int_{\Gamma} \bigl(\phi - h_{ +} \partial_z \phi\bigr) \partial_n \bigl(\phi - h_{ +} \partial_z \phi\bigr) - \phi \partial_n \phi + O(h^2) \\
            &= \int_{\Gamma} \Big[ - h_{ +} (\partial_z \phi)(\partial_n \phi) - \phi \partial_n \bigl( h_{ +} \partial_z \phi \bigr) \Big] + O(h^2) = - 2 \int_{\Gamma} h_{ +} (\partial_z \phi)(\partial_n \phi) + O(h^2) \\ 
            &= - 2 \int_{\R^d} h_{ +} \big(\mathrm{G}[\vect{\gamma}]\psi\big)(\partial_z\phi\circ \vect{\gamma}) + O(h^2).
      \end{align*}
      To handle the second integral, one first observes that each element $\vect{x}\in\overline{\Omega_+ - \Omega}$ can be written uniquely as $\vect{x} = \vect{\gamma}(\vec{a}) + b\nvec{z}$ for some $\vec{a}\in\R^d$ and $b\in \big[0,h_+(\vec{a})\big]$. This provides a convenient coordinate system in this domain. Working on the closure of $\Omega_+ - \Omega$ allows to handle the case where $h_+(\vec{a}) = 0$ more easily. One can verify that, in this coordinate frame, the volume element of $\R^{d+1}$ is written as $\d\vect{x} = n_z\, \d\vec{a}\,\d b + \mathcal{O}(h)$ and hence
      \begin{align*}
            \int_{\Omega_{+} - \Omega} \big| \n \phi_{ +} \big|^2 &= \int_{\R^d} \int_{0}^{h(\vec{a})} \Big[ \big| \n \phi_{ +} \big|^2 \bigl( \vect{\gamma}(\vec{a}) + b \nvec{z} \bigr) \Big]\, n_z(\vec{a}) \, \d b\, \d \vec{a} 
            = \int_{\R^d} \int_{0}^{h(\vec{a})} \big| \n \phi \big|^2 \bigl( \vect{\gamma}(\vec{a})\bigr) \,  n_z(\vec{a}) \, \d b\, \d \vec{a} + O(h^2) \\
            &= \int_{\R^d} h_{ +}(\vec{a}) \, \big| \n \phi \big|^2 \bigl(\vect{\gamma}(\vec{a})\bigr) \, n_z(\vec{a}) \, \d \vec{a} + O(h^2).
      \end{align*}

      The treatment of $h_-$ is carried out similarly, with $\phi$ in place of $\phi_+$ and some potential $\phi_-$ defined in the domain $\Omega_-$ in place of $\phi$. One eventually finds the same derivative. The other components of $\delta_{\vect{\gamma}}\mathrm{K}$ are obtained in a similar manner. This concludes the proof of the lemma.
\end{proof}

\vspace*{1em}

\remark Taking a closer look at the variational derivatives of $\mathrm{K}$ with respect to the components of $\vect{\gamma}$ in lemma \ref{lemma:func_deriv_kinetic} above, one observes that the shape derivative cannot be written as a variation in the normal direction. This seems to contradict Hadamard's structure theorem \cites{hadamard_1908}[thm. 3.6 of chap. 9]{delfour_zolesio_2011}[thm. 5.9.1]{henrot_pierre_2018}. This is due to the fact that $\mathrm{K}$ does not fall exactly into Hadamard's definition of a \textit{shape functional} since it depends on a parametrisation $\vect{\gamma}(t)$ of $\Gamma_i(t)$, and not simply on the shape of $\Gamma_i(t)$. This is a stronger dependency requirement.\qed \\

\begin{lemma}\label{lemma:func_deriv_potential} Functional shape derivatives of the potential energy $\mathrm{U}[\vect{\gamma}]$ defined in \eqref{eq:potential_energy_functional} are given by
      \begin{equation*}
            \frac{\delta \mathrm{U}}{\delta \gamma_x} = g \gamma_z n_x\qquad\text{and}\qquad \frac{\delta \mathrm{U}}{\delta \gamma_y} = g \gamma_z n_y\quad\text{(in 3D only)} \qquad\text{and}\qquad \frac{\delta \mathrm{U}}{\delta \gamma_z} = g \gamma_z n_z
      \end{equation*}
\end{lemma}

\vspace*{1em}

\begin{proof}
      Lemma \ref{lemma:func_deriv_potential} follows from direct computations of the variational derivative.
\end{proof}

% Direct computations in 2D and 3D yield the result. In 2D,
% \begin{align*}
%       \mathrm{U}[\vect{\gamma} + \vect{h}] 
%       &= \frac{g}{2}\int_{\R} (\gamma_z + h_z)^2 \partial_a (\gamma_x + h_x) = \mathrm{U}[\vect{\gamma}] + g \int_{\R} \frac{\gamma_z^2}{2} \partial_a h_x + \gamma_z h_z \partial_a \gamma_x + O(\vect{h}^2) \\
%       &= \mathrm{U}[\vect{\gamma}] + g \int_{\R} \gamma_z (h_z \partial_a \gamma_x - h_x \partial_a \gamma_z) + O(\vect{h}^2) = \mathrm{U}[\vect{\gamma}] + g \int_{\R} \gamma_z \vect{h} \cdot \vect{n} + O(\vect{h}^2)
% \end{align*}
% while in 3D,
% \begin{align*}
%       \mathrm{U}[\vect{\gamma} + \vect{h}] 
%       %&= \frac{g}{2} \int_{\R^2} \bigl( \gamma_z + h_z \bigr)^2 \, \nvec{z} \cdot \bigl( \partial_{1} (\vect{\gamma} + \vect{h}) \times \partial_{2} (\vect{\gamma} + \vect{h}) \bigr) \\
%       &= \mathrm{U}[\vect{\gamma}] + g \int_{\R^2} \gamma_z h_z \nvec{z} \cdot \vect{n} + \frac{\gamma_z^2}{2} \nvec{z} \cdot \bigl( \partial_{1} \vect{h} \times \partial_{2} \vect{\gamma} + \partial_{1} \vect{\gamma} \times \partial_{2} \vect{h} \bigr) + O(\vect{h}^2) \\
%       &= \mathrm{U}[\vect{\gamma}] + g \int_{\R^2} \gamma_z h_z \nvec{z} \cdot \vect{n} + \gamma_z \vect{h} \cdot \bigl( \partial_{2} \gamma_z \nvec{z} \times \partial_{1} \vect{\gamma} - \partial_{1} \gamma_z \nvec{z} \times \partial_{2} \vect{\gamma} \bigr) + O(\vect{h}^2) \\
%       &= \mathrm{U}[\vect{\gamma}] + g \int_{\R^2} \gamma_z h_z \nvec{z} \cdot \vect{n} + \gamma_z \vect{h} \cdot \bigl( n_x \nvec{x} + n_y \nvec{y} \bigr) + O(\vect{h}^2)
% \end{align*}

\vspace*{1em}

\remark Lemmas \ref{lemma:func_deriv_action}, \ref{lemma:func_deriv_kinetic} and \ref{lemma:func_deriv_potential} may be generalised to any surface dimension $d>2$ as well, using the decomposition of the normal vector using the exterior product, 
$
      \vect{n} = \star\big(\vec{\vect{\tau}}_1 \wedge \cdots \wedge \vec{\vect{\tau}}_d\big)
$ 
with $\star$ Hodge's star operator.\qed

\subsection{Prescribing the tangential velocity}
\label{sec:complete_variational_principle}

In Section \ref{sec:incomplete_variational_principle}, it has been established that the Lagrangian functional \eqref{eq:incomplete_lagrangian} does not fully describe the system \eqref{eq:bw}, but only the normal advection of the free surface, \textit{i.e.} the physical movement. Of course, the tangential advection of the surface elements can be prescribed with a constraint. This is the subject of the present section where such constraint is realised through a Lagrange multipliers approach. We will later prove, in Section \ref{sec:hamiltonian_total} below, that these Lagrange multipliers correspond to the tangential momenta and effectively makes the Hamiltonian structure complete.

\subsubsection[The case d=1]{The case $d=1$}\label{subsec:critical_points_2D} To fix the tangential velocity, one can try to reach a critical point of the Lagrangian $\mathcal{L}$ while enforcing the value of $\vect{\tau}\cdot\partial_t\vect{\gamma}$ concomitantly. From the final discussion of sec. \ref{sec:incomplete_critical_points_2D} (which also holds in 3D, sec. \ref{sec:incomplete_critical_points_3D}), we know that it should not alter the equations for either $\vect{n}\cdot\partial_t\vect{\gamma}$ or $\partial_t\psi$, but simply select a solution from the aforementioned continuum of critical points.  In 2D ($d=1$), this can be achieved introducing a Lagrange multiplier $\lambda$ and adding the following terms to $\mathcal{L}$,
\begin{equation*}
      \int_{0}^{T}\!\!\!\!\int_{\R} \lambda\, \Big\{\vect{\tau}\cdot\partial_t\vect{\gamma} - \big| \partial_a \vect{\gamma} \big|^2 v[\vect{\gamma},\psi] \Big\}\,\d a\d t = \mathcal{A}_{\vect{\tau}}[\vect{\gamma},\psi,\lambda] - \int_{0}^{T} \lambda(t)\mathrm{V}\big[\psi(t),\vect{\gamma}(t)\big]\,\d t,
\end{equation*}
a \textit{tangential action} time-dependent functional $\mathcal{A}_{\vect{\tau}}$ and the \textit{tangential velocity} $\mathrm{V}$, where possible choices for $v$ have been discussed in sec. \ref{sec:free_surface}. For example, in the purely Lagrangian case, one has $| \partial_a \vect{\gamma} |^2v[\psi,\vect{\gamma}] = \partial_a\psi$. The \say{complete} Lagrangian is then
\begin{align}
      \mathcal{L}_{\text{tot.}}[\vect{\gamma},\psi,\lambda] &= \mathcal{L}[\vect{\gamma},\psi] + \mathcal{A}_{\vect{\tau}}[\vect{\gamma},\psi,\lambda] - \int_{0}^{T} \lambda(t)\mathrm{V}\big[\psi(t),\vect{\gamma}(t)\big]\,\d t \nonumber \\
      &= \int_{0}^{T}\!\!\!\!\int_{\R} \psi\, \left\{\vect{n}\cdot\partial_t\vect{\gamma} - \frac{1}{2}\cdot \mathrm{G}[\vect{\gamma}]\psi \right\}\,\d a\d t \label{eq:tot_lagrangian}\\ &+ \int_{0}^{T}\!\!\!\!\int_{\R} \lambda\, \Big\{\vect{\tau}\cdot\partial_t\vect{\gamma} - \big| \partial_a \vect{\gamma} \big|^2 v[\vect{\gamma},\psi] \Big\}\,\d a\d t - \frac{g}{2}\int_{0}^{T}\!\!\!\!\int_{\R} n_z(\gamma_z)^2\,\d a\d t . \nonumber
\end{align}

\remarkref{remark:legendre_transform} The Lagrangian functional $\mathcal{L}_{\text{tot.}}$ defined by \eqref{eq:tot_lagrangian} naturally takes the shape of a Legendre transform. From this, one infers that $\psi$ can be seen as the momentum associated with the normal velocity while $\lambda$ corresponds to the tangential momentum.\qed\\

We now study the critical points of $\mathcal{L}_{\text{tot.}}$. This shall provide an evolution equation for the novel unknown $\lambda$. We begin by computing the variational derivative of the tangential action.\\

\begin{lemma}\label{lemma:func_deriv_tangential_action_2D}
      In 2D, variational derivatives of $\mathcal{A}_{\vect{\tau}}$ with respect to $\vect{\gamma}$ and $\lambda$ are given by
      \begin{align*}
            \frac{\delta\mathcal{A}_{\vect{\tau}}}{\delta \vect{\gamma}} &= - \partial_a\big(\lambda \partial_t \vect{\gamma} \big) - \partial_t\big( \lambda \partial_a \vect{\gamma} \big) & \text{and} &&
            \frac{\delta\mathcal{A}_{\vect{\tau}}}{\delta\lambda} &= \vect{\tau}\cdot \partial_t \vect{\gamma}
      \end{align*}
\end{lemma}\

From both lemmas \ref{lemma:func_deriv_action} and \ref{lemma:func_deriv_tangential_action_2D}, one can express the variational derivatives of the total action as a matrix-valued skew-symmetric operator acting on time derivatives of the unknowns,
\begin{equation}\label{eq:derivative_total_action_matrix}
      \begin{bmatrix}
            \delta_{\gamma_x} \mathcal{A}_{\vect{\tau}} \\
            \delta_{\gamma_z} \mathcal{A}_{\vect{\tau}} \\
            \delta_{\psi}     \mathcal{A}_{\vect{\tau}} \\
            \delta_{\lambda}  \mathcal{A}_{\vect{\tau}} 
      \end{bmatrix} + \begin{bmatrix}
            \delta_{\gamma_x} \mathcal{A} \\
            \delta_{\gamma_z} \mathcal{A} \\
            \delta_{\psi}     \mathcal{A} \\
            \delta_{\lambda}  \mathcal{A} 
      \end{bmatrix} = \begin{bmatrix}
            - \partial_a(\lambda \lcdot) - \lambda \partial_a\lcdot & - \partial_a\psi & -n_x & -\tau_x \\
            \partial_a\psi & - \partial_a(\lambda \lcdot) - \lambda \partial_a\lcdot & -n_z & -\tau_z \\
            n_x & n_z & 0 & 0 \\
            \tau_x & \tau_z & 0 & 0
      \end{bmatrix} 
      \begin{bmatrix}
            \partial_t \gamma_x \\
            \partial_t \gamma_z \\
            \partial_t \psi     \\
            \partial_t \lambda
      \end{bmatrix},
\end{equation}
with $\partial_a(\lambda \lcdot)$ (respectively $\partial_a\lcdot$) the operator defined by $f\mapsto \partial_a(\lambda f)$ (resp. $f\mapsto \partial_af$) for any function $f$ once-differentiable in $a$.

Computing the functional derivative of $\mathrm{V}[\psi,\vect{\gamma}]$ is costly and not particularly enlightening. In fact, there is no way to do it. Indeed, the result depends on the chosen velocity $v$ and we work in the general setting where no particular choice of $v$ has been made. However, it will not contribute to the resulting dynamic, as a result of theorem \ref{thm:lambda_zero_equiv_breaking_waves} below. So we do not need to compute it. We are thus ready to obtain the partial differential equations governing the critical points of $\mathcal{L}_{\text{tot.}}$,
\begin{subequations}\label{eq:critical_points_total_lagrangian_2D}
\begin{align}
      0 = \frac{\delta \mathcal{L}_{\text{tot.}}}{\delta \psi} &= \vect{n} \cdot \partial_t\vect{\gamma} - \mathrm{G}[\vect{\gamma}]\psi \textcolor{myblue!75!black}{-\ \lambda \cdot \frac{\delta \mathrm{V}}{\delta\psi}}, \label{eq:Ltot_critical_psi}\\
      \begin{aligned}
      0 = \vect{n} \cdot \frac{\delta \mathcal{L}_{\text{tot.}}}{\delta \vect{\gamma}} \\
      \phantom{\frac{1}{x}}
      \end{aligned} &\  
      \begin{aligned}
            = \left[ -\partial_t\psi - \frac{1}{2}\cdot \big|\n\phi\big|^2 -g\gamma_z \right] \big| \partial_a \vect{\gamma} \big|^2 
            &+ \partial_a\psi \big( \vect{\tau}\cdot \partial_t\vect{\gamma} \big) + \mathrm{G}[\vect{\gamma}]\psi \big(\vect{n}\cdot\n\phi\big) \\ 
            & \textcolor{myblue!75!black}{-\ \partial_a\lambda \big(\vect{n}\cdot\partial_t\vect{\gamma}\big) - 2\lambda \big(\vect{n}\cdot\partial_t\vect{\tau}\big) - \lambda \vect{n} \cdot \frac{\delta \mathrm{V}}{\delta \vect{\gamma} } },
      \end{aligned} \label{eq:Ltot_critical_normal} \\
      0 = \vect{\tau} \cdot \frac{\delta \mathcal{L}_{\text{tot.}}}{\delta \vect{\gamma}} &= \partial_a\psi \Big( \mathrm{G}[\vect{\gamma}]\psi - \vect{n}\cdot \partial_t\vect{\gamma} \Big) \textcolor{myblue!75!black}{ -\ \partial_t\Big(\big|\partial_a \vect{\gamma}\big|^2\cdot \lambda\Big) - \partial_a\lambda \big(\vect{\tau}\cdot \partial_t \vect{\gamma}\big) - \lambda \vect{\tau} \cdot \frac{\delta \mathrm{V}}{\delta \vect{\gamma} } }, \label{eq:Ltot_critical_tangential} \\
      0 = \frac{\delta \mathcal{L}_{\text{tot.}}}{\delta \lambda} &= \vect{\tau} \cdot \partial_t \vect{\gamma} - \big|\partial_a \vect{\gamma}\big|^2 v\big[ \psi, \vect{\gamma} \big], \label{eq:Ltot_critical_lambda}
\end{align}
\end{subequations}
where we highlighted the terms involving the Lagrange multiplier $\lambda$ in \textcolor{myblue!75!black}{blue}. The equation for $\lambda$ yields the correct tangential evolution of the parametrisation $\vect{\gamma}$ while the evanescence of $\vect{\tau} \cdot \delta_{\vect{\gamma}} \mathcal{L}_{\text{tot.}}$ provides an evolution equation for $\lambda$.

At first sight, it may seem that the various occurrences of $\lambda$ in \eqref{eq:critical_points_total_lagrangian_2D} (\textit{i.e.} the \textcolor{myblue!75!black}{highlighted} terms) actually spoil the set of equations by preventing equivalence with \eqref{eq:bw_1D}. However, should $\lambda$ be equal to zero, then this would not be the case as the system (\ref{eq:Ltot_critical_psi}, \ref{eq:Ltot_critical_normal}, \ref{eq:Ltot_critical_lambda}) would be exactly \eqref{eq:bw_1D}. Furthermore, one notices that $\lambda=0$ is indeed a solution to \eqref{eq:Ltot_critical_tangential}. This observation yields theorem \ref{thm:lambda_zero_equiv_breaking_waves} below in the case $d=1$.

\subsubsection[The case d=2]{The case $d=2$}\label{subsec:critical_points_3D} In three-dimensional physical space, one needs to use two Lagrange multipliers $\lambda^1$ and $\lambda^2$ to fix the two-dimensional tangential velocity. This is achieved adding two functionals $\mathcal{A}_{\vect{\tau}_1}$ and $\mathcal{A}_{\vect{\tau}_2}$ similar to the tangential action in \eqref{eq:tot_lagrangian}, yielding
\begin{align}
      \mathcal{L}_{\text{tot.}}[\vect{\gamma},\psi,\lambda^1,\lambda^2] &= \mathcal{L}[\vect{\gamma},\psi] + \mathcal{A}_{\vect{\tau}_1}[\vect{\gamma},\psi,\lambda^1] + \mathcal{A}_{\vect{\tau}_2}[\vect{\gamma},\psi,\lambda^2] - \int_{0}^{T} \lambda^j(t)\mathrm{V}_j\big[\psi(t),\vect{\gamma}(t)\big]\,\d t \nonumber \\
      &= \int_{0}^{T}\!\!\!\!\int_{\R^2} \psi\, \left\{\vect{n}\cdot\partial_t\vect{\gamma} - \frac{1}{2}\cdot \mathrm{G}[\vect{\gamma}]\psi \right\}\,\d \vec{a}\d t + \int_{0}^{T}\!\!\!\!\int_{\R^2} \lambda^1\, \Big\{\vect{\tau}_1\cdot\partial_t\vect{\gamma} - g_{1j} v^j[\vect{\gamma},\psi] \Big\}\,\d \vec{a}\d t \label{eq:tot_lagrangian_3d}\\ 
      &+ \int_{0}^{T}\!\!\!\!\int_{\R^2} \lambda^2\, \Big\{\vect{\tau}_2\cdot\partial_t\vect{\gamma} - g_{2j} v^j[\vect{\gamma},\psi] \Big\}\,\d \vec{a}\d t - \frac{g}{2}\int_{0}^{T}\!\!\!\!\int_{\R^2} n_z(\gamma_z)^2\,\d \vec{a}\d t, \nonumber
\end{align}
with $\vect{\tau}_j = \partial_{a^j}\vect{\gamma}$ ($j=1,2$), $v^1$ and $v^2$ the (contravariant) components of the tangential velocity along $\vect{\tau}_1$ and $\vect{\tau}_2$ respectively, and $\mathrm{V}_j$ ($j=1,2$) the associated functionals. The two multipliers $\lambda^1$ and $\lambda^2$ actually correspond to the (contravariant) components of a tangent vector $\vec{\lambda}$. The constraints introduced above are obtained contracting \eqref{eq:interface_evolution} with $\vect{\tau}_1$ and $\vect{\tau}_2$.

Notice that lemma \ref{lemma:func_deriv_tangential_action_2D} is easily extended to both $\mathcal{A}_{\vect{\tau}_1}$ and $\mathcal{A}_{\vect{\tau}_2}$ in 3D as they share similar structures, yielding the following result.

\begin{lemma}\label{lemma:func_deriv_tangential_action_3D}
      In 3D, variational derivatives of $\mathcal{A}_{\vect{\tau}_j}$ $(j=1,2)$ with respect to $\vect{\gamma}$ and $\lambda^j$ are given by
      \begin{align*}
            \frac{\delta\mathcal{A}_{\vect{\tau}_j}}{\delta \vect{\gamma}} &= - \partial_{a^j}\big(\lambda^j \partial_t \vect{\gamma} \big) - \partial_t\big( \lambda^j \partial_{a^j} \vect{\gamma} \big) & \text{and} &&
            \frac{\delta\mathcal{A}_{\vect{\tau}_j}}{\delta\lambda^j} &= \vect{\tau}_j\cdot \partial_t \vect{\gamma}.
      \end{align*}
\end{lemma}

Therefore, making use of lemmas \ref{lemma:func_deriv_action}, \ref{lemma:func_deriv_kinetic} and \ref{lemma:func_deriv_potential} of Section \ref{subsubsec:func_deriv}, along with lemma \ref{lemma:func_deriv_tangential_action_3D}, we obtain a set of six PDEs describing critical points of $\mathcal{L}_{\text{tot}.}$ whenever $d=2$, namely
\begin{subequations}\label{eq:critical_points_total_lagrangian_3D}
\begin{align}
      0 = \frac{\delta \mathcal{L}_{\text{tot.}}}{\delta \psi} 
      &= \vect{n} \cdot \partial_t\vect{\gamma} - \mathrm{G}[\vect{\gamma}]\psi\, \textcolor{myblue!75!black}{-\ \lambda^1 \cdot \frac{\delta \mathrm{V}_1}{\delta\psi}} \,\textcolor{myred}{-\ \lambda^2 \cdot \frac{\delta \mathrm{V}_2}{\delta\psi}}, \\
      0 = \frac{\delta \mathcal{L}_{\text{tot.}}}{\delta \lambda^1} 
      &= \vect{\tau}_1 \cdot \Big[\partial_t \vect{\gamma} - v^1\vect{\tau}_1 - v^2\vect{\tau}_2 \Big] \\
      0 = \frac{\delta \mathcal{L}_{\text{tot.}}}{\delta \lambda^2} 
      &= \vect{\tau}_2 \cdot \Big[\partial_t \vect{\gamma} - v^1\vect{\tau}_1 - v^2\vect{\tau}_2 \Big] \\
      \begin{aligned}
      0 = \vect{n} \cdot \frac{\delta \mathcal{L}_{\text{tot.}}}{\delta \vect{\gamma}} \\
      \phantom{\frac{1}{x}}
      \end{aligned} &\ \begin{aligned} 
            = \bigg[ -\partial_t\psi - \frac{1}{2} & \cdot \big|\n\phi\big|^2 -g\gamma_z + \partial_t \vect{\gamma} \cdot \n\phi \bigg] (\det\tensor{g})\, \textcolor{myblue!75!black}{ 
                  - \vect{n} \cdot \partial_{a^1} \Big[ \lambda^1 \partial_t\vect{\gamma} \Big] - \lambda^1 \vect{n}\cdot \partial_t\vect{\tau}_1
             } \\
            & \textcolor{myblue!75!black}{
                  -\, \lambda^1 \vect{n}\cdot \frac{\delta \mathrm{V}_1}{\delta \vect{\gamma}}
            }
            \textcolor{myred}{
                  - \vect{n} \cdot \partial_{a^2} \Big[ \lambda^2 \partial_t\vect{\gamma} \Big] - \lambda^2 \vect{n}\cdot \partial_t\vect{\tau}_2 - \lambda^2 \vect{n}\cdot \frac{\delta \mathrm{V}_2}{\delta \vect{\gamma}}
            } ,
      \end{aligned} \\
      \begin{aligned}
      0 = \vect{\tau}_1 \cdot \frac{\delta \mathcal{L}_{\text{tot.}}}{\delta \vect{\gamma}} \\ \phantom{\frac{1}{x}}
      \end{aligned}
      &\, \begin{aligned}
      = \partial_{a^1}\psi \Big( \mathrm{G}[\vect{\gamma}]\psi - \vect{n}\cdot \partial_t\vect{\gamma} \Big) 
      & \textcolor{myblue!75!black}{ 
            \, - \, \vect{\tau}_1 \cdot \partial_{a^1} \Big[ \lambda^1 \partial_t\vect{\gamma} \Big] 
            - \lambda^1 \vect{\tau}_1\cdot \partial_t\vect{\tau}_1
            - \lambda^1 \vect{\tau}_1\cdot \frac{\delta \mathrm{V}_1}{\delta \vect{\gamma}} - g_{11} \partial_t\lambda^1
       } \\ 
       &\textcolor{myred}{ 
            \, -\, \vect{\tau}_1 \cdot \partial_{a^2} \Big[ \lambda^2 \partial_t\vect{\gamma} \Big] 
            - \lambda^2 \vect{\tau}_1\cdot \partial_t\vect{\tau}_2
            - \lambda^2 \vect{\tau}_1\cdot \frac{\delta \mathrm{V}_2}{\delta \vect{\gamma}} - g_{12} \partial_t\lambda^2
       },
      \end{aligned} \label{eq:Ltot_critical_tangential_3D1} \\
      \begin{aligned}
      0 = \vect{\tau}_2 \cdot \frac{\delta \mathcal{L}_{\text{tot.}}}{\delta \vect{\gamma}} \\ \phantom{\frac{1}{x}}
      \end{aligned}
      &\, \begin{aligned}
      = \partial_{a^2}\psi \Big( \mathrm{G}[\vect{\gamma}]\psi - \vect{n}\cdot \partial_t\vect{\gamma} \Big) 
      & \textcolor{myblue!75!black}{ 
            \, - \, \vect{\tau}_2 \cdot \partial_{a^1} \Big[ \lambda^1 \partial_t\vect{\gamma} \Big] 
            - \lambda^1 \vect{\tau}_2\cdot \partial_t\vect{\tau}_1
            - \lambda^1 \vect{\tau}_2\cdot \frac{\delta \mathrm{V}_1}{\delta \vect{\gamma}} - g_{21} \partial_t\lambda^1
       } \\ 
       &\textcolor{myred}{ 
            \, -\, \vect{\tau}_2 \cdot \partial_{a^2} \Big[ \lambda^2 \partial_t\vect{\gamma} \Big] 
            - \lambda^2 \vect{\tau}_2\cdot \partial_t\vect{\tau}_2
            - \lambda^2 \vect{\tau}_2\cdot \frac{\delta \mathrm{V}_2}{\delta \vect{\gamma}} - g_{22} \partial_t\lambda^2
       },
      \end{aligned} \label{eq:Ltot_critical_tangential_3D2}
\end{align}
\end{subequations}
where contributions from the $\lambda^1$ contraint (respectively the $\lambda^2$ constraint) are highlighted in \textcolor{myblue!75!black}{blue} (resp. in \textcolor{myred}{red}). As in the two-dimensional case, should $\lambda^1 = \lambda^2 = 0$, then the pair $(\vect{\gamma},\psi)$ would solve the Breaking Waves equations \eqref{eq:bw} with prescribed tangential velocity $\vect{v} = v^j\vect{\tau}_j$.

\begin{nodots}
\subsubsection[Under what conditions are critical points of L\_tot solutions to \eqref{eq:bw}?]{Under what conditions are critical points of $\mathcal{L}_{\text{tot.}}$ solutions to \eqref{eq:bw}?} This is the subject of the following theorem.
\end{nodots}

\begin{thm}\label{thm:lambda_zero_equiv_breaking_waves}
      If $(\vect{\gamma},\psi,\vec{\lambda})$ is a critical point of the Lagrangian $\mathcal{L}_{\mathrm{tot.}}$ with initial data $(\vect{\gamma}_0,\psi_0,\vec{0})$, and if $\vec{\lambda}=0$ is the unique solution of (\ref{eq:Ltot_critical_tangential}) in 2D, or (\ref{eq:Ltot_critical_tangential_3D1},\ref{eq:Ltot_critical_tangential_3D2}) in 3D, corresponding to a vanishing initial datum, then $(\vect{\gamma},\psi)$ is a solution of the Breaking Waves equations \eqref{eq:bw} with initial data $(\vect{\gamma}_0,\psi_0)$.
\end{thm}\

A less formal statement would be: if $(\vect{\gamma},\psi,\vec{\lambda})$ is a critical point of the Lagrangian $\mathcal{L}_{\mathrm{tot.}}$ with $\vec{\lambda} = 0$, then $(\vect{\gamma},\psi)$ is a solution of the Breaking Waves equations \eqref{eq:bw}. This result is a direct consequence of the discussions at the end of sections \ref{subsec:critical_points_2D} and \ref{subsec:critical_points_3D}. It only holds if the solutions of \eqref{eq:critical_points_total_lagrangian_2D} in 2D and \eqref{eq:critical_points_total_lagrangian_3D} in 3D are unique. Indeed, in that case, $\vec{\lambda} = 0$ is the only possibility.

\section{Hamiltonian structure of the Breaking Waves equations \eqref{eq:bw}}
\label{sec:hamiltonian_structure}

The aim of this penultimate section is to derive two complete (\textit{i.e.} prescribing the value of $\vect{v}$) Hamiltonian structures associated with \eqref{eq:bw}. Consequently, they will be non-degenerate.

Incomplete symplectic structures of the irrotational free-surface Euler system have previously been introduced by \textcite{bridges_donaldson_2011} or \textcite{craig_2017} in 2D, and \textcite{benjamin_olver_1982} in 3D. We discuss them in section \ref{sec:hamiltonian_degenerate} below and, in particular, we relate their incompleteness to their incapicity to prescribe the tangential velocity, similarly to the critical points of the Lagrangian $\mathcal{L}$ in section \ref{sec:incomplete_variational_principle} above. 

Then, in section \ref{sec:hamiltonian_total} we use the Lagrange multiplier $\vec{\lambda}$ introduced in section \ref{sec:variational_principle} to complete the structures of \cite{benjamin_olver_1982,bridges_donaldson_2011}, in effect taking the Legendre transform of $\mathcal{L}_{\text{tot.}}$. The resulting symplectic matrix being uneasy to work with, we prove in section \ref{sec:hamiltonian_alternative} that one can obtain an alternative complete Hamiltonian structure by artificially discarding the diagonal differential operators appearing in \eqref{eq:derivative_total_action_matrix}, yielding a symplectic matrix that is more satisfactory, at the cost of loosing the closedness condition of the associated symplectic structure.

\subsection{Degenerate Hamiltonian structures found in the literature}
\label{sec:hamiltonian_degenerate}

We first detail the non-degeneracy of the symplectic structures of \cite{benjamin_olver_1982,bridges_donaldson_2011,craig_2017}. This allows to understand how introducing the tangential velocity through a constraint, as in section \ref{sec:complete_variational_principle}, will make the resulting symplectic matrix non-degenerate. 

Given a parametrisation $\vect{\gamma}(t):\R^d\to\R^{d+1}$ and a surface potential $\psi(t):\R^d\to\R$ at fixed time $t$, the physical energy $E(t)$ of Euler's system \eqref{eq:euler} corresponds to the Hamiltonian functional introduced in \eqref{eq:incomplete_lagrangian}. Indeed,
\begin{align*}
      \mathrm{H}\big[\vect{\gamma}(t), \psi(t)\big] &= \frac{1}{2} \int_{\R^d} \psi(t)\, \mathrm{G}\big[\vect{\gamma}(t)\big]\psi(t)\, \d \vec{a} + \frac{g}{2} \int_{\R^d} \big(\gamma_z(t)\big)^2\, n_z(t) \d \vec{a} \\
      &= \frac{1}{2} \int_{\Gamma_i(t)} \phi\, (\nvec{n} \cdot \n\phi)\,\d S + \frac{g}{2} \int_{\Gamma_i(t)} z^2 n_z\,\d S = \frac{1}{2}\int_{\Omega(t)} \big|\n\phi\big|^2\,\d \vect{x} + \int_{\Omega(t)} gz \,\d \vect{x} = E(t).
\end{align*}
We now understand the choice of normalisation for the Dirichlet-to-Neumann operator: it hides the factor $\sqrt{\det\,\tensor{g}_t}$ appearing in the surface element (the superficial measure $\d S$) of $\Gamma_i(t)$.

As already noted in remark \ref{remark:legendre_transform}, the Lagrangian functional $\mathcal{L}$ defined in \eqref{eq:incomplete_lagrangian} naturally looks like a Legendre transform, where $\psi$ could be interpreted as the momentum conjugate to the normal velocity $\vect{n}\cdot\partial_t\vect{\gamma}$. Therefore, the functional derivative of $\mathcal{A}$ generates the symplectic matrix associated with the Hamiltonian functional $\mathrm{H}$. Indeed, one can write
\begin{equation*}
      \begin{bmatrix}
            \delta_{\gamma_x}\mathcal{A} \\ \delta_{\gamma_z}\mathcal{A} \\ \delta_{\psi}\mathcal{A}
      \end{bmatrix} = \begin{bmatrix}
            0 & - \partial_a\psi & -n_x \\ \partial_a \psi & 0 & -n_z \\ n_x & n_z & 0
      \end{bmatrix} \begin{bmatrix}
            \partial_t\gamma_x \\ \partial_t \gamma_z \\ \partial_t \psi
      \end{bmatrix} \quad\text{in 2D, and}\quad \begin{bmatrix}
            \delta_{\gamma_x}\mathcal{A} \\ \delta_{\gamma_y}\mathcal{A} \\ \delta_{\gamma_z}\mathcal{A} \\ \delta_{\psi}\mathcal{A}
      \end{bmatrix} = \begin{bmatrix}
            0 & j_{z} & -j_{y} & -n_x \\ -j_{z} & 0 & j_{x} & -n_y \\ j_{y} & -j_{x} & 0 & -n_z \\ n_x & n_y & n_z & 0
      \end{bmatrix} \begin{bmatrix}
            \partial_t\gamma_x \\ \partial_t \gamma_y \\ \partial_t \gamma_z \\ \partial_t \psi
      \end{bmatrix}\quad\text{in 3D,}
\end{equation*}
the coefficients $j_{x}$, $j_{y}$ and $j_{z}$ being the components of the vector $\vect{j} = \vect{n}\times\n\phi$. Indeed, 
\begin{equation*}
\begin{array}{rclcl}
      j_{z} 
            &=& \partial_{a^1} \psi \partial_{a^2} \gamma_z - \partial_{a^1} \gamma_z \partial_{a^2} \psi
            &=& n_x \partial_y\phi - n_y \partial_x\phi, \\
      j_{y} 
            &=& \partial_{a^1} \psi \partial_{a^2} \gamma_y - \partial_{a^1} \gamma_y \partial_{a^2} \psi 
            &=& n_z \partial_x\phi - n_x \partial_z\phi, \\
      j_{x} 
            &=& \partial_{a^1} \psi \partial_{a^2} \gamma_x - \partial_{a^1} \gamma_x \partial_{a^2} \psi
            &=& n_y \partial_z\phi - n_z \partial_y\phi.
\end{array}
\end{equation*}
Writing the above equations as $\delta_{\mathbf{U}}\mathcal{A} = \tensor{J}[\mathbf{U}]\partial_t\mathbf{U}$, with $\mathbf{U} = [\vect{\gamma},\psi]$, the equations \eqref{subeq:lagrangian_critical_points_2D} and \eqref{subeq:lagrangian_critical_points_3D} describing the critical points of $\mathcal{L}$, respectively in 2D and 3D, become exactly Hamilton's equations $\tensor{J}[\mathbf{U}]\partial_t\mathbf{U} = \delta_{\mathbf{U}}\mathrm{H}$. To the author's knowledge, this was written originally in the appendix of \cite{benjamin_olver_1982}. It also appears in \cite{benjamin_1987, benjamin_bridges_1997, bridges_donaldson_2011}. The discussion at the end of sections \ref{sec:incomplete_critical_points_2D} and \ref{sec:incomplete_critical_points_3D} regarding the absence of reference to the tangential velocity $\vect{v}$ still applies here.

The infinite-dimensional bilinear form $\omega(\mathbf{A},\mathbf{B}) = \langle \mathbf{B} , \tensor{J}[\mathbf{U}] \mathbf{A}\rangle_{L^2(\R^d)}$, with $\langle \lcdot , \lcdot\rangle_{L^2(\R^d)}$ denoting the inner product of $L^2(\R^d)$, associated with the symplectic matrix $\tensor{J}[\mathbf{U}]$ is closed since it originates from the functional $\mathcal{A}$ through $\omega = \d \mathcal{A}$, the exterior derivative in infinite dimensions being defined \textit{e.g.} in \cite[chap. 1]{kuksin_2000}. However it is degenerate. This is a consequence of the non-invertible nature of $\tensor{J}(\mathbf{U})$ for all $\mathbf{U}$. Indeed, the kernel of $\tensor{J}(\mathbf{U})$ is spanned by vectors of the form
\begin{equation}\label{eq:kernel}
      \begin{bmatrix} \partial_a \vect{\gamma} \\ \partial_a\psi \end{bmatrix} \in \ker\,\tensor{J}[\mathbf{U}]\quad\text{in 2D},\qquad \begin{bmatrix} \partial_{a^1} \vect{\gamma} \\ \partial_{a^1}\psi \end{bmatrix}, \begin{bmatrix} \partial_{a^2} \vect{\gamma} \\ \partial_{a^2}\psi \end{bmatrix} \in \ker\,\tensor{J}[\mathbf{U}]\quad\text{in 3D},
\end{equation}
that is, a tangent vector $\vect{\tau}\in \mathrm{T}\Gamma_i(t)$ and the associated tangential derivative of $\psi$ taken along $\vect{\tau}$, written as $\vect{\tau}\cdot\n\phi$. Since $\tensor{J}[\mathbf{U}]$ fails to be invertible, one cannot rewrite the critical points equations \eqref{subeq:lagrangian_critical_points_2D} and \eqref{subeq:lagrangian_critical_points_3D} in the more familiar manner $\partial_t\mathbf{U} = \tensor{J}^{-1}[\mathbf{U}]\delta_{\mathbf{U}}\mathrm{H}$.\\

\textcite{craig_2017} proposed a different symplectic structure, rewriting the one-dimensional Breaking Waves equations \eqref{eq:bw_1D} as
\begin{equation*}
      \tensor{J}'[\vect{\gamma}]\cdot\frac{\partial}{\partial t} \begin{bmatrix}
            \vect{\gamma} \\ \psi
      \end{bmatrix} = \begin{bmatrix}
            \delta_{\vect{\gamma}}\mathrm{H} \\ \delta_\psi\mathrm{H}
      \end{bmatrix} + \mathrm{tangential\ terms}\qquad\text{with}\qquad \tensor{J}'[\vect{\gamma}]\begin{bmatrix}
            \vect{\alpha} \\ \beta
      \end{bmatrix} = \begin{bmatrix}
            - \vect{n} \beta \\ \vect{n}\cdot \vect{\alpha}
      \end{bmatrix} = \begin{bmatrix}
            \tensor{0} & - \vect{n} \\ \vect{n}^{\top} & 0
      \end{bmatrix}\begin{bmatrix}
            \vect{\alpha} \\ \beta
      \end{bmatrix}.
\end{equation*}
The symplectic matrix $\tensor{J}'[\vect{\gamma}]$ is obtained from $\tensor{J}[\mathbf{U}]$ removing the terms involving $\psi$, at the cost of non longer corresponding to a closed 2-form. It does not trivialise the kernel either. Furthermore, the terms involving the tangential velocity must now be artificially added to the equations.\\

\remarkname{Energy conservation} The operators $\tensor{J}[\mathbf{U}]$ and $\tensor{J}'[\vect{\gamma}]$ differs from the canonical symplectic matrix. They are however skew-symmetric so that conservation of the physical energy $E(t) = \mathrm{H}\big[\vect{\gamma}(t),\psi(t)\big]$ actually holds even with these incomplete Hamiltonian structures.\qed

\subsection{Overcoming the degeneracy: fixing the tangential velocity}
\label{sec:hamiltonian_total}

We now show that the Lagrange multiplier $\vec{\lambda}$, introduced in section \ref{sec:complete_variational_principle} to enforce the tangential velocity as a constraint, in fact permits to complete the Hamiltonian structure of \textcite{benjamin_olver_1982} too. The total Lagrangian functional $\mathcal{L}_{\text{tot}.}$ can be used to compute a non-degenerate Hamiltonian structure by simply taking the Legendre transform. Fortunately, this is done readily noticing that the components of $\vec{\lambda}$ are momenta associated with the tangential advection of the free surface.

\subsubsection{Closed and non-degenerate Hamiltonian structure in 2D} We start by setting $d=1$. The PDEs \eqref{eq:critical_points_total_lagrangian_2D} describing the critical points of $\mathcal{L}_{\text{tot}.}$ can be rewritten as
\begin{equation}\label{eq:Hamilton_complete_left}
      \begin{bmatrix}
            -\Lambda_{\lambda} & - \partial_a\psi & -n_x & -\tau_x \\
            \partial_a\psi & -\Lambda_{\lambda} & -n_z & -\tau_z \\
            n_x & n_z & 0 & 0 \\
            \tau_x & \tau_z & 0 & 0
      \end{bmatrix} 
      \begin{bmatrix}
            \partial_t \gamma_x \\
            \partial_t \gamma_z \\
            \partial_t \psi     \\
            \partial_t \lambda
      \end{bmatrix} = \begin{bmatrix} 
            \delta_{\gamma_x}\mathrm{H}_{\text{tot.}} \\
            \delta_{\gamma_z}\mathrm{H}_{\text{tot.}} \\
            \delta_{\psi}\mathrm{H}_{\text{tot.}} \\
            \delta_{\lambda}\mathrm{H}_{\text{tot.}}
      \end{bmatrix} \qquad\text{where}\qquad \mathrm{H}_{\text{tot.}} = \mathrm{H} + \int_{\R} \lambda v[\vect{\gamma},\psi] \big| \partial_a \gamma \big|^2,
\end{equation}
with $\Lambda_{\lambda} = (\partial_a(\lambda \lcdot) + \lambda \partial_a\lcdot)$ the skew-symmetric operator appearing in lemma \ref{lemma:func_deriv_tangential_action_2D}. These are Hamilton's equation with a symplectic matrix-valued operator $\tensor{J}_{\text{tot.}}(\mathbf{U})$, now of even dimension and with $\mathbf{U} = [\gamma_x,\gamma_z,\psi,\lambda]$. The off-diagonal $2\times 2$ blocks now have full-rank as they comprise components of both the tangential and normal vectors $\vect{\tau}$ and $\vect{n}$. 

Making use of lemma \ref{lemma:func_deriv_tangential_action_2D}, we know that the associated two-form $\omega_{\text{tot.}}(\mathbf{A},\mathbf{B}) = \langle \mathbf{B} , \tensor{J}[\mathbf{U}] \mathbf{A}\rangle_{L^2(\R)}$ is closed because $\omega_{\text{tot.}} = \d( \mathcal{A} + \mathcal{A}_{\vect{\tau}})$, meaning that $\omega_{\text{tot.}}$ is not affected by the evolution of the system. Denoting the components of $\mathbf{A}$ as $[\mathrm{A}_x, \mathrm{A}_z, \mathrm{A}_{\psi}, \mathrm{A}_{\lambda}]$ (and similar for $\mathbf{B}$), the action of the two-form $\omega_{\text{tot.}}$ on $(\mathbf{A},\mathbf{B})$ is
\begin{align*}
      \omega_{\text{tot.}}(\mathbf{A},\mathbf{B}) = \int_{\R} \bigg\{ & \mathrm{A}_x \partial_{a}(\lambda \mathrm{B}_x) - \mathrm{B}_x \partial_{a}(\lambda \mathrm{A}_x) + \mathrm{A}_z \partial_{a}(\lambda \mathrm{B}_z) - \mathrm{B}_z \partial_{a}(\lambda \mathrm{A}_x) + (\partial_a\psi)\big( \mathrm{A}_x\mathrm{B}_z - \mathrm{A}_z\mathrm{B}_x \big) \\
      & - \mathrm{A}_\psi \big( n_x \mathrm{B}_x + n_z \mathrm{B}_z \big) + \mathrm{B}_\psi \big( n_x \mathrm{A}_x + n_z \mathrm{A}_z \big) - \mathrm{A}_\lambda \big( \tau_x \mathrm{B}_x + \tau_z \mathrm{B}_z \big) + \mathrm{B}_\lambda \big( \tau_x \mathrm{A}_x + \tau_z \mathrm{A}_z \big)  \bigg\}.
\end{align*}
One readily checks that vectors $\mathbf{B}$ whose first three components lie in the kernel \eqref{eq:kernel} of the matrix $\tensor{J}[\vect{\gamma},\psi]$ do not make $\omega_{\text{tot.}}(\mathbf{A},\mathbf{B})$ vanish for every $\mathbf{A}$, no matter the value of the last component $B_{\lambda}$. In fact, this structure is non-degenerate. To see this, it is enough to notice that one can also write \eqref{eq:critical_points_total_lagrangian_2D} with the symplectic matrix put on the other side of the equality, as such:
\begin{equation}\label{eq:Hamilton_complete_right_2D}
      \arraycolsep=3pt\def\arraystretch{1.1}
      \begin{bmatrix} 
            \partial_t \gamma_x \\ \partial_t \gamma_z \\ \partial_t \psi \\ \partial_t \lambda
      \end{bmatrix} = \frac{1}{\big| \partial_a \vect{\gamma} \big|^2}
      \left[\begin{array}{cc} 
            \begin{array}{cc}
                  \phantom{-\,} 0\phantom{_{x}} & \phantom{-\,} 0\phantom{_{x}} \\ 
                  \phantom{-\,} 0\phantom{_{x}} & \phantom{-\,} 0\phantom{_{x}}
            \end{array} &
            \begin{array}{rr}
                  n_x & \tau_x \\
                  n_z & \tau_z
            \end{array} \\
            \begin{array}{rr}
                  -n_x & -n_z \\
                  -\tau_x & -\tau_z
            \end{array} &
            \tensor{M}[\mathbf{U}]
      \end{array}\right]
      \begin{bmatrix} 
            \delta_{\gamma_x} \mathrm{H}_{\text{tot.}} \\ 
            \delta_{\gamma_z} \mathrm{H}_{\text{tot.}} \\
            \delta_{\psi} \mathrm{H}_{\text{tot.}} \\
            \delta_{\lambda} \mathrm{H}_{\text{tot.}}
      \end{bmatrix} ,
\end{equation}
with the lower-right block $\tensor{M}[\mathbf{U}]$ being the matrix-valued differential operator whose action is governed by
\begin{equation*}
      \arraycolsep=10pt\def\arraystretch{1.5}
      \tensor{M}[\mathbf{U}] \begin{bmatrix} 
            \cfrac{\delta \mathrm{H}_{\text{tot.}}}{\delta \psi} \\ \phantom{\cdots} \\
            \cfrac{\delta \mathrm{H}_{\text{tot.}}}{\delta \lambda}
      \end{bmatrix} = \begin{bmatrix} 
            - (\partial_a\lambda)\cdot \cfrac{\delta \mathrm{H}_{\text{tot.}}}{\delta \psi} - 2\lambda \vect{n}\cdot \partial_a \left( \cfrac{\vect{n}}{|\partial_a \vect{\gamma}|^2} \cfrac{\delta \mathrm{H}_{\text{tot.}}}{\delta \psi} \right)
            & (\partial_a\psi) \cdot \cfrac{\delta \mathrm{H}_{\text{tot.}}}{\delta \lambda} - \cfrac{2 \lambda \vect{n} \cdot (\partial_a \vect{\tau}) }{|\partial_a \vect{\gamma}|^2} \cdot \cfrac{\delta \mathrm{H}_{\text{tot.}}}{\delta \lambda} \\
             \phantom{\cdots} & \\
            -(\partial_a\psi) \cdot \cfrac{\delta \mathrm{H}_{\text{tot.}}}{\delta \psi} - \cfrac{2 \lambda \vect{\tau} \cdot (\partial_a \vect{n}) }{|\partial_a \vect{\gamma}|^2} \cdot \cfrac{\delta \mathrm{H}_{\text{tot.}}}{\delta \psi}
            & - (\partial_a\lambda)\cdot \cfrac{\delta \mathrm{H}_{\text{tot.}}}{\delta \lambda} - 2\lambda \vect{\tau}\cdot \partial_a \left( \cfrac{\vect{\tau}}{|\partial_a \vect{\gamma}|^2} \cfrac{\delta \mathrm{H}_{\text{tot.}}}{\delta \psi} \right)
      \end{bmatrix}.
\end{equation*}
This matrix-valued differential operator in fact corresponds to a Schur complement. It can also be written as
\begin{equation*}
      \tensor{M}[\mathbf{U}] = 
      \begin{bmatrix} 
            n_x & n_z \\ \tau_x & \tau_z
      \end{bmatrix}
      \begin{bmatrix} 
            -\Lambda_{\lambda} & - \partial_a\psi \\
            \partial_a\psi & -\Lambda_{\lambda}
      \end{bmatrix}
      \begin{bmatrix} 
            n_x & n_z \\ \tau_x & \tau_z
      \end{bmatrix}^{ - 1}.
\end{equation*}
This relation involving the blocks forming the matrix $\tensor{J}_{\text{tot.}}[\mathbf{U}]$, it can be extended to three space dimensions readily (see next section).

Through long calculations that we omit here, one can check that the matrix-valued operator appearing in the right-hand side of \eqref{eq:Hamilton_complete_right_2D} is the inverse of $\tensor{J}_{\text{tot.}}[\mathbf{U}]$, so that \eqref{eq:Hamilton_complete_right_2D} can be written as $\partial_t \mathbf{U} = \tensor{J}_{\text{tot.}}^{-1}[\mathbf{U}]\delta_{\mathbf{U}}\mathrm{H}_{\text{tot.}}$, the usual form of Hamilton's equations. From this, one concludes that $\omega_{\text{tot.}}$ is non-degenerate.

\subsubsection{Closed and non-degenerate Hamiltonian structure in 3D} Extension to the three-dimensional setting is straightforward. Equations \eqref{eq:critical_points_total_lagrangian_3D} can indeed be rewritten as
\begin{equation}\label{eq:Hamilton_complete_left_3D}
      \begin{bmatrix} 
            \tensor{E}[\vect{\gamma},\vect{p}] & -\tensor{F}^{\top}[\vect{\gamma}] \\
            \tensor{F}[\vect{\gamma}] & \tensor{0}
      \end{bmatrix}
      \begin{bmatrix} 
            \partial_t \vect{\gamma} \\ \partial_t \vect{p}
      \end{bmatrix} 
      = 
      \begin{bmatrix}
            \delta_{\vect{\gamma}}\mathrm{H}_{\text{tot.}} \\
            \delta_{\vect{p}}\mathrm{H}_{\text{tot.}}
      \end{bmatrix} ,
\end{equation}
where $\vect{p} = [\psi,\vec{\lambda}]$ denotes the $(d+1)$-dimensional vector containing momenta, with the $3\times 3$ blocks $\tensor{E}$ and $\tensor{F}$ defined as
\begin{equation}\label{eq:block_matrices_hamiltonian_3D}
      \tensor{E}[\vect{\gamma},\vect{p}] = 
      \begin{bmatrix} 
            - \Lambda_{\vec{\lambda}} & j_z & - j_y \\
            - j_z & - \Lambda_{\vec{\lambda}} & j_x \\
            j_y & - j_x & - \Lambda_{\vec{\lambda}}
      \end{bmatrix} 
      \qquad\text{and}\qquad
      \tensor{F}[\vect{\gamma}] =
      \begin{bmatrix} 
            n_x & n_y & n_z \\
            \tau_{1,x} & \tau_{1,y} & \tau_{1,z} \\
            \tau_{2,x} & \tau_{2,y} & \tau_{2,z}
      \end{bmatrix},
\end{equation}
$\Lambda_{\vec{\lambda}}$ denoting the operator $\partial_{a^j}\big( \lambda^j \lcdot \big) + \lambda^j \big(\partial_{a^j}\lcdot\big)$, and with the three-dimensional total Hamiltonian
\begin{equation*}
      \mathrm{H}_{\text{tot.}}[\vect{\gamma},\vect{p}] = \mathrm{H}[\vect{\gamma},\psi] + \int_{\R^d} \lambda^j g_{jk} v^k[\vect{\gamma},\psi]\,\d\vec{a}.
\end{equation*}

Equations \eqref{eq:Hamilton_complete_left_3D} are Hamilton's equations $\tensor{J}_{\text{tot.}}[\mathbf{U}]\partial_t\mathbf{U} = \delta_{\mathbf{U}}\mathrm{H}$ with $\mathbf{U}$ now corresponding to $[\vect{\gamma},\vect{p}]$. The matrix-valued differential operator $\tensor{J}_{\text{tot.}}[\mathbf{U}]$ defines a closed symplectic two-form $\omega_{\text{tot.}}$, as in the 2D case. Its action on two vector-valued functions $\mathbf{A} = [\vect{q}_a,\vect{p}_a]$ and $\mathbf{B} = [\vect{q}_b,\vect{p}_b]$ is given by
\begin{align*}
      \omega_{\text{tot.}}(\mathbf{A},\mathbf{B}) = \int_{\R^d} \bigg\{ 
            & \big( \vect{n}\cdot \vect{q}_b \big)\big( \vect{q}_a \cdot \n\phi \big) 
            - \big( \vect{n}\cdot \vect{q}_a \big)\big( \vect{q}_b \cdot \n\phi \big) 
            + \vect{q}_a \cdot \partial_{a^j}\big[ \lambda^j \vect{q}_b \big]
            - \vect{q}_b \cdot \partial_{a^j}\big[ \lambda^j \vect{q}_a \big] \\
            & 
            + \vect{p}_b \cdot \tensor{F}[\vect{\gamma}] \vect{q}_a
            - \vect{p}_a \cdot \tensor{F}[\vect{\gamma}] \vect{q}_b
      \bigg\}\,\d\vec{a}.
\end{align*}
On readily checks that the normal component of $\n\phi$ does not contribute to this integral. The non-degeneracy of $\omega_{\text{tot.}}$ is a consequence of the invertible nature of $\tensor{J}_{\text{tot.}}[\mathbf{U}]$, following itself from the fact that \eqref{eq:Hamilton_complete_left_3D} can be rewritten with the symplectic matrix on the right-hand side,
\begin{equation}\label{eq:Hamilton_complete_right_3D}
      \begin{bmatrix}
            \partial_t \vect{\gamma} \\
            \partial_t \vect{p}
      \end{bmatrix} 
      =
      \begin{bmatrix} 
            \tensor{0} & \tensor{F}^{ - 1}[\vect{\gamma}] \\
            -\tensor{F}^{ - \top}[\vect{\gamma}] & \tensor{M}[\vect{\gamma},\vect{p}]
      \end{bmatrix}
      \begin{bmatrix} 
            \delta_{\vect{\gamma}}\mathrm{H}_{\text{tot}.} \\
            \delta_{\vect{p}}\mathrm{H}_{\text{tot}.}
      \end{bmatrix} 
      \qquad\text{where}\qquad 
      \tensor{M}[\vect{\gamma},\vect{p}] = \tensor{F}^{ - \top}[\vect{\gamma}] \tensor{E}[\vect{\gamma},\vect{p}] \tensor{F}^{ - 1}[\vect{\gamma}].
\end{equation}
Everything is explicit here because the inverse of the matrix $\tensor{F}$ can be computed explicitly using the components $g^{jk}$ of the inverse surface metric $\tensor{g}^{-1}_t$, yielding
\begin{equation*}
      \tensor{F}^{ - 1}[\vect{\gamma}] = 
      \begin{bmatrix}
            n_x & \tau_{1,x} & \tau_{2,x} \\
            n_y & \tau_{1,y} & \tau_{2,y} \\
            n_z & \tau_{1,z} & \tau_{2,z}
      \end{bmatrix}
      \begin{bmatrix}
            (\det \tensor{g}_t)^{ - 1} & 0 & 0 \\
            0 & g^{11} & g^{12} \\
            0 & g^{21} & g^{22}
      \end{bmatrix} .
\end{equation*}

\remarkname{Higher dimensions} The only missing ingredients one would need to obtain an extension to higher, non-physical, dimensions $d>2$ of the structure presented in this section are generalisations of lemmas \ref{lemma:func_deriv_action}, \ref{lemma:func_deriv_kinetic}, \ref{lemma:func_deriv_potential} and \ref{lemma:func_deriv_tangential_action_3D}. Then the reasoning of the present section would apply and yield a $(2d+2)\times(2d+2)$ symplectic matrix-valued operator $\tensor{J}_{\text{tot.}}[\mathbf{U}]$.\qed

\subsection{An alternative symplectic structure that is not closed}
\label{sec:hamiltonian_alternative}

Whilst the non-degeneracy of $\omega_{\text{tot.}}$ is a most-valuable property that any symplectic structure should enjoy (because it allows to define the inverse of the symplectic matrix), we now lift the other condition, \textit{i.e.} that such structure should be closed too. Indeed, doing so, one eventually gets an alternative structure associated with the Breaking Waves equations \eqref{eq:bw} that is easier and more natural. The price to pay, however, is that the supplementary unknown(s) $\vec{\lambda}$ no longer corresponds to a Lagrange multiplier. For this reason, it is renamed $\vec{\beta}$ in this section.

\subsubsection{Alternative Hamiltonian structure in 2D} Once again, let us start with the easier case $d=1$. Theorem \ref{thm:lambda_zero_equiv_breaking_waves} states that the only physically-relevant case is the one where $\lambda = 0$. In that case, all the highlighted terms in \eqref{eq:critical_points_total_lagrangian_2D} are in fact zero. Artificially discarding the ones yielding the skew-symmetric operators lying on the diagonal of the matrix $\tensor{J}_{\text{tot.}}[\mathbf{U}]$ in \eqref{eq:Hamilton_complete_left}, and renaming $\lambda$ as $\beta$ to distinguish it from a Lagrange multiplier, leads to
\begin{equation}\label{eq:alternative_Hamiltonian_equations_2D}
      \begin{aligned}
      \vect{n} \cdot \partial_t\vect{\gamma} 
            &= \mathrm{G}[\vect{\gamma}]\psi \textcolor{myblue!75!black}{+\ \beta \cdot \frac{\delta \mathrm{V}}{\delta\psi}},\\
      \vect{\tau} \cdot \partial_t \vect{\gamma} 
            &= \big|\partial_a \vect{\gamma}\big|^2 v\big[ \psi, \vect{\gamma} \big], \\
      \big| \partial_a \vect{\gamma} \big|^2 \cdot \partial_t\psi 
            &= \left[ - \frac{1}{2}\cdot \big|\n\phi\big|^2 -g\gamma_z \right] \big| \partial_a \vect{\gamma} \big|^2 
            + \partial_a\psi \big( \vect{\tau}\cdot \partial_t\vect{\gamma} \big) + \mathrm{G}[\vect{\gamma}]\psi \big(\vect{n}\cdot\n\phi\big)
             \textcolor{myblue!75!black}{ - \beta \vect{n} \cdot \frac{\delta \mathrm{V}}{\delta \vect{\gamma} } },
      \\
      \textcolor{myblue!75!black}{ \big|\partial_a \vect{\gamma}\big|^2 \cdot \partial_t\beta} 
            &= \partial_a\psi \Big( \mathrm{G}[\vect{\gamma}]\psi - \vect{n}\cdot \partial_t\vect{\gamma} \Big) \textcolor{myblue!75!black}{ -\, \beta \vect{\tau} \cdot \frac{\delta \mathrm{V}}{\delta \vect{\gamma} } }.
      \end{aligned}
\end{equation}
One readily checks that solutions of this system where $\beta = 0$ are in fact solutions of \eqref{eq:bw_1D}. The Theorem \ref{thm:lambda_zero_equiv_breaking_waves} holds for this above system too. Note that the new dummy unknown $\beta$ taking the place of $\lambda$ from the previous section is not a Lagrange multiplier, nor can it be interpreted as a tangential momentum.

Introducing the alternative Hamiltonian $\mathrm{H}_{\text{alt.}}[\vect{\gamma},\psi,\beta] = \mathrm{H}_{\text{tot.}}[\vect{\gamma},\psi,\beta]$, \textit{i.e.} simply obtained replacing $\lambda$ by the new unknown $\beta$, we can rephrase \eqref{eq:alternative_Hamiltonian_equations_2D} as
\begin{equation}
\label{eq:Hamiltonian_alternative_2D}
\arraycolsep=3pt\def\arraystretch{1.1}
\begin{split}
      \begin{bmatrix} 
            \partial_t \gamma_x \\ \partial_t \gamma_z \\ \partial_t \psi \\ \partial_t \beta
      \end{bmatrix} = \frac{1}{\big| \partial_a \vect{\gamma} \big|^2}
      &\left[\begin{array}{cccc} 
            0 & 0 & n_x & \tau_x \\ 
            0 & 0 & n_z & \tau_z \\
            -n_x & -n_z & 0 & \partial_a\psi \\
            -\tau_x & -\tau_z & - \partial_a \psi & 0
      \end{array}\right] 
      \begin{bmatrix} 
            \delta_{\gamma_x} \mathrm{H}_{\text{alt.}} \\ 
            \delta_{\gamma_z} \mathrm{H}_{\text{alt.}} \\
            \delta_{\psi} \mathrm{H}_{\text{alt.}} \\
            \delta_{\beta} \mathrm{H}_{\text{alt.}}
      \end{bmatrix} \\
      &\quad\text{or}\quad
      \left[\begin{array}{cccc} 
                  0 & -\partial_a\psi & -n_x & -\tau_x \\
                  \partial_a \psi & 0 & -n_z & -\tau_z \\
                  n_x & n_z & 0 & 0 \\
                  \tau_x & \tau_z & 0 & 0
      \end{array}\right]
      \begin{bmatrix} 
            \partial_t \gamma_x \\ \partial_t \gamma_z \\ \partial_t \psi \\ \partial_t \beta
      \end{bmatrix} =
      \begin{bmatrix} 
            \delta_{\gamma_x} \mathrm{H}_{\text{alt.}} \\ 
            \delta_{\gamma_z} \mathrm{H}_{\text{alt.}} \\
            \delta_{\psi} \mathrm{H}_{\text{alt.}} \\
            \delta_{\beta} \mathrm{H}_{\text{alt.}}
      \end{bmatrix}.
\end{split}
\end{equation}
The two matrices appearing in the above equations being inverse of one another, the associated two-form is non-degenerate. It is not closed, however.

\subsubsection{Alternative Hamiltonian structure in 3D} Following the same procedure with \eqref{eq:critical_points_total_lagrangian_3D} in place of \eqref{eq:critical_points_total_lagrangian_2D}, yields the following new set of PDEs, not corresponding to critical points of \eqref{eq:tot_lagrangian_3d} any more, but for which theorem \ref{thm:lambda_zero_equiv_breaking_waves} still applies,
\begin{subequations}\label{eq:alternative_Hamiltonian_equations_3D}
\begin{align}
      \vect{n} \cdot \partial_t \vect{\gamma} &= \mathrm{G}[\vect{\gamma}]\psi \textcolor{myblue!75!black}{\ +\ \beta^j \ \frac{\delta \mathrm{V}_j}{\delta \psi}} \\
      \vect{\tau}_j \cdot \partial_t \vect{\gamma} &= \vect{\tau}_j \cdot \vect{v} \\
      (\det\,\tensor{g}_t)\cdot\partial_t \psi &= \left[ - \frac{1}{2}\cdot \big|\n\phi\big|^2 - g\gamma_z + \partial_t \vect{\gamma} \cdot \n\phi \right] (\det\,\tensor{g}_t)\textcolor{myblue!75!black}{\ -\ \beta^j \vect{n} \cdot \frac{\delta \mathrm{V}_j}{\delta \vect{\gamma}}}\\
      \textcolor{myblue!75!black}{g_{jk}\cdot \partial_t \beta^k} &= (\partial_{a^j}\psi) \Big( \mathrm{G}[\vect{\gamma}] - \vect{n} \cdot \partial_t \vect{\gamma} \Big) \textcolor{myblue!75!black}{\ -\ \beta^{\ell} \vect{\tau}_j \cdot \frac{\delta\mathrm{V}_{\ell}}{\delta \vect{\gamma}}}.
\end{align}
\end{subequations}
As soon as the supplementary unknown $\vec{\beta}$ vanishes, the terms coloured in \textcolor{myblue!75!black}{blue} vanish and one recovers the Breaking Waves equations \eqref{eq:bw} in 3D.

Introducing the alternative Hamiltonian $\mathrm{H}_{\text{alt.}}$ in the same manner as in 2D, one obtain Hamilton's equations,
\begin{subequations}
\begin{equation}\label{eq:Hamiltonian_alternative_3D}
      \begin{bmatrix} 
            \tensor{E}[\vect{\gamma},\psi] & -\tensor{F}^{\top}[\vect{\gamma}] \\
            \tensor{F}[\vect{\gamma}] & \tensor{0} \\
      \end{bmatrix} 
      \begin{bmatrix} 
            \partial_t\vect{\gamma} \\
            \partial_t\vect{p}
      \end{bmatrix} 
      = 
      \begin{bmatrix} 
            \delta_{\vect{\gamma}}\mathrm{H} \\
            \delta_{\vect{p}}\mathrm{H}
      \end{bmatrix} 
      \qquad\text{or}\qquad
      \begin{bmatrix}
            \partial_t\vect{\gamma} \\
            \partial_t\vect{p}
      \end{bmatrix} 
      = \begin{bmatrix} 
            \tensor{0} & -\tensor{F}^{ - 1}[\vect{\gamma}] \\
            \tensor{F}^{ - \top}[\vect{\gamma}] & \tensor{M}[\vect{\gamma},\psi] \\
      \end{bmatrix}
      \begin{bmatrix} 
            \delta_{\vect{\gamma}}\mathrm{H} \\
            \delta_{\vect{p}}\mathrm{H}
      \end{bmatrix},
\end{equation}
with $\tensor{F}$ the matrix whose rows consist of the vectors $\vect{n}$, $\vect{\tau}_1$ and $\vect{\tau}_2$, already defined in \eqref{eq:block_matrices_hamiltonian_3D}, and the skew-symmetric submatrices $\tensor{E}$ and $\tensor{M}$ now are
\begin{equation}
      \tensor{E}[\vect{\gamma},\psi] = 
      \begin{bmatrix}
            0 & j_z & - j_y\\
            - j_z & 0 & j_x \\
            j_y & - j_x& 0
      \end{bmatrix} 
      \qquad\text{and}\qquad
      \tensor{M}[\vect{\gamma},\psi] = 
      \begin{bmatrix}
            0 & g^{1j} (\partial_{a^j}\psi) & g^{2j} (\partial_{a^j}\psi) \\
            - g^{1j} (\partial_{a^j}\psi) & 0 & 0 \\
            - g^{2j} (\partial_{a^j}\psi) & 0 & 0
      \end{bmatrix} .
\end{equation}
\end{subequations}

As in the 2D case, this alternative Hamiltonian structure is non-degenerate. It can be extended readily to higher dimensions $d>2$. While being easier to work with than the one discussed in section \ref{sec:hamiltonian_total}, one easily checks that it is not closed: $\d\omega_{\text{alt.}} \neq 0$, with $\omega_{\text{alt.}}$ defined as $\omega_{\text{tot.}}$ but with the symplectic matrix appearing in \eqref{eq:Hamiltonian_alternative_3D}. One says that it is almost symplectic.

\section{Overturning waves and the link with the Water Waves equations}
\label{sec:link_bw_ww}

The inverse function theorem allows us to highlight the link between the usual Water Waves equations \eqref{eq:ww} and the Breaking Waves system \eqref{eq:bw} of section \ref{sec:BW_eqs}. This is the subject of the following result, where solutions of the former are constructed from solutions of the latter.\\

\begin{thm}\label{thm:equivalence_ww_bw}
      Let $(\vect{\gamma},\psi)$ be smooth solutions of the breaking Waves equations \eqref{eq:bw} and $\vec{a}\in\R^d$ be a regular point of the horizontal parametrisation $\vec{\gamma}(t):\R^d\to\R^d$ at time $t\geqslant 0$, \emph{i.e.} such that $\det\,\na_a\vec{\gamma}(\vec{a}) \neq 0$. Then, the horizontal parametrisation $\vec{X}_t(\vec{a}) = \vec{\gamma}(t,\vec{a})$ is invertible on a neighborhood of $\vec{a}\in\R^d$ with inverse $\vec{A}_t(\vec{x}) = \vec{X}_t^{-1}(\vec{x})$ defined on a neighborhood of $\vec{X}_t(\vec{a})\in\R^d$. Now, the functions $(\eta,\xi)$ defined as
      \begin{equation*}
            \eta(t,\vec{x}) = \gamma_z\bigl(t, \vec{A}_t(\vec{x})\bigr)\qquad\text{and}\qquad \xi(t,\vec{x}) = \psi\bigl(t, \vec{A}_t(\vec{x})\bigr).
      \end{equation*}
      are solutions of the Water Waves equations \eqref{eq:ww} at time $t\geqslant 0$.
\end{thm}\

\begin{proof} The idea of the following argument is to use $\vec{\gamma}$ as a new parameter. Owing to the inverse function theorem, this can only be done in an open neighborhood $U$ of $\vec{a}\in\R^d$ if $\det\,\na_{\! a}\vec{\gamma}(\vec{a}) \neq 0$. Then, it is just a matter of changing the set of coordinates describing the free surface $\Gamma_i(t)$.

We will only work out the most difficult $d=2$ case, corresponding to three physical dimensions. Indeed, once it has been dealt with, the 2D case shall follow instantly using the $y$ variable as a dummy transversal coordinate.

At fixed time $t\geqslant 0$, the map $\vec{a}\mapsto \vec{X}_t(\vec{a})$ provides a one-to-one correspondence between each parameter $\vec{a}\in U$ and the horizontal variable $\vec{x}$ in an open neighborhood $V$ of $\vec{X}_t(\vec{a})$. Let $\vec{A}_t(\vec{x})$ be its inverse at time $t\geqslant 0$, whose existence is guaranteed. It satisfies
\begin{equation}\label{eq:ch2_inverseXt}
      \na_{\! x} \vec{A}_t(\vec{x}) = \Big[ \bigl(\na_{\! a} \vec{X}_t\bigr)\circ \vec{A}_t(\vec{x}) \Big]^{-1} = \Big[ \na_{\! a} \vec{\gamma} \big( t, \vec{A}_t(\vec{x}) \big) \Big]^{-1}.
\end{equation}
A straightforward application of the chain rule yields
\begin{equation}\label{eq:ch2_useful_ids}
      \begin{split}
            \na_{\! x}\eta(t,\vec{x}) &= \na_{\! x}\Big( \gamma_z\big(t, \vec{A}_t(\vec{x})\big) \Big) = \na_{\! x} \vec{A}_t(\vec{x}) \cdot \Big[\na_{\! a}\gamma_z \big(t,\vec{A}_t^{-1}\big) \Big] = \big[\na_{\! a} \vec{X}_t\circ \vec{A}_t(\vec{x})\big]^{-1} \cdot \Big[\na_{\! a}\gamma_z \big(t,\vec{A}_t^{-1}\big) \Big]\\
            \na_{\! x}\xi(t,\vec{x}) &= \na_{\! x}\Big( \psi\big(t, \vec{A}_t(\vec{x}) \big) \Big) = \big[\na_{\! a} \vec{X}_t\circ \vec{A}_t(\vec{x})\big]^{-1} \cdot \Big[\na_{\! a}\psi \big(t,\vec{A}_t^{-1}\big) \Big]
      \end{split}
\end{equation}
where we made use of (\ref{eq:ch2_inverseXt}) multiple times. 

Non-normalised tangent and normal vectors are altered during such change of coordinates. A quick calculation provides the tangent vector(s) associated with the graph parametrisation, namely
\begin{align*}
      \partial_x\Big(\vect{\gamma}\big(t,\vec{A}_t(\vec{x})\big)\Big) &= 
      \begin{bmatrix}
            1 \\ 0 \\ \partial_x\eta(t,\vec{x})
      \end{bmatrix}\quad\text{and}\quad \partial_y\Big(\vect{\gamma}\big(t,\vec{A}_t(\vec{x})\big)\Big) = 
      \begin{bmatrix}
            0 \\ 1 \\ \partial_y\eta(t,\vec{x})
      \end{bmatrix}.
\end{align*}
In all cases, the associated unnormalised normal vector $\vect{n}(t,\vec{x})$ is (slightly abusing the notation)
\begin{equation}\label{eq:lagrange_to_euler_normal_vector}
      \vect{n}(t,\vec{x}) = \begin{bmatrix} - \na_{\! x} \eta \\ 1 \end{bmatrix} = \frac{\vect{n}(t,\vec{a})}{n_z(t,\vec{a})},
\end{equation}
$\vect{n}(t,\vec{a})$ denoting the (unnormalised) normal vector associated with the original parametrisation with parameter $\vec{a}$, with vertical component $n_z$. The factor $n_z$ appears as a normalisation factor when moving from one parametrisation to the other because $n_z = \det \na_{\! a} \vec{\gamma}$. Without loss of generality, we can assume that $n_z > 0$ in $U$, meaning that the normal vector points upward. Should this not be the case, the simple preliminary substitution $a^1\mapsto -a^1$ changes the orientation of the normal vector accordingly. This amounts to assume that $\vec{a}\mapsto \vec{X}_t(\vec{a})$ preserves the orientation.

Before obtaining $\partial_t\eta$ and $\partial_t\xi$, we can use the soon-to-become superfluous equation for $\vec{\gamma}$ to compute the time evolution of the inverse mapping $\vec{A}_t$. We compute,
\begin{align*}
      0 &= \partial_t\Big( \vec{\gamma}\bigl(t,\vec{A}_t(\vec{x})\bigr) \Big) \\
      &= \partial_t\vec{\gamma}\bigl(t,\vec{A}_t(\vec{x})\bigr) + \partial_t \vec{A}_t(\vec{x}) \cdot \big[\na_{\! a} \vec{X}_t \circ \vec{A}_t(\vec{x})\big],
\end{align*}
yielding, making use of \eqref{eq:bw},
\begin{equation}
      (\partial_t\vec{A}_t) \circ \vec{X}_t(\vec{a}) = -\left( \frac{\mathrm{G}[\vect{\gamma}]\psi}{\det \tensor{g}_t} \, \begin{bmatrix} n_x \\ n_y \end{bmatrix}  + v^1 \begin{bmatrix} \tau_{1,x} \\ \tau_{1,y} \end{bmatrix} + v^2 \begin{bmatrix} \tau_{2,x} \\ \tau_{2,y} \end{bmatrix} \right) \cdot \big[\na_{\! a} \vec{X}_t \big]^{-1}.
\end{equation}

One can now obtain the time evolution of $\eta$ and $\xi$ from the Breaking Waves system \eqref{eq:bw}. We begin by transforming the equation for the evolution of the \say{Lagrangian} unknown $\gamma_z(t,\vec{a})$ into an equation for the evolution of the corresponding \say{Eulerian} one $\eta(t,\vec{x})$,
\begin{align*}
      \partial_t\eta =&\ \partial_t\Big[ \gamma_z\bigl(t,\vec{A}_t\bigr) \Big]
      = \partial_t\gamma_z\bigl(t,\vec{A}_t\bigr) + \partial_t\vec{A}_t \cdot \na_{\! a}\gamma_z\bigl(t,\vec{A}_t\bigr)
      = \partial_t\gamma_z\bigl(t,\vec{A}_t\bigr) - \partial_t \vec{\gamma}(t,\vec{A}_t) \big[\partial_t\vec{X}_t\circ \vec{A}_t\big]^{-1} \cdot \na_{\! a}\gamma_z\bigl(t,\vec{A}_t\bigr) \\
      =& \ \frac{\mathrm{G}[\vect{\gamma}]\psi}{\det \tensor{g}_t} 
      \Big( n_z - \begin{bmatrix} n_x & n_y \end{bmatrix} \cdot \big[\partial_t\vec{X}_t\big]^{-1} \cdot \big(\na_{\! a}\gamma_z\big) \Big) \circ \vec{A}_t + v^j \Big( \tau_{j,z} - \begin{bmatrix} \tau_{j,x} & \tau_{j,y} \end{bmatrix} \cdot \big[\partial_t\vec{X}_t\big]^{-1} \cdot \big(\na_{\! a}\gamma_z\big) \Big) \circ \vec{A}_t \\
      =& \sqrt{1 + (\na_{\! x}\eta)^2}\, \nvec{n} \cdot \n\phi \Bigl(t, \vect{\gamma}\bigl( t, \vec{A}_t \bigr)\Bigr) = \sqrt{1 + (\na_{\! x}\eta)^2}\, \nvec{n} \cdot \n\phi \Bigl(t, \vec{x} , \eta(t,\vec{x})\Bigr) = \mathrm{G}[\eta]\xi
\end{align*}
where $\mathrm{G}[\eta]$ is the usual Dirichlet-to-Neumann operator, associated with the graph parametrisation. We recover the advection equation on $\eta$ that appears in the Water Waves equations \eqref{eq:ww}. The cancelling of the terms involving the tangential velocity is a consequence of
\begin{equation*}
      \tau_{1,z} = \partial_{a^1} \gamma_z = \begin{bmatrix} 1 & 0 \end{bmatrix} \cdot \big[ \na_{\! a} \vec{X}_t \big] \big[ \na_{\! a} \vec{X}_t \big]^{-1} \cdot \na_{\! a} \gamma_z = \begin{bmatrix} \tau_{1,x} & \tau_{1,y} \end{bmatrix} \cdot \big[ \na_{\! a} \vec{X}_t \big]^{-1} \cdot \na_{\! a} \gamma_z,
\end{equation*}
and another similar relation that holds for $\tau_{2,z}$. We have also used the following property of the components of the normal vector,
\begin{equation*}
      \begin{bmatrix} n_x \\ n_y \end{bmatrix} = 
      \begin{bmatrix} 
            - \partial_{a^2} \gamma_y & \partial_{a^1} \gamma_y \\
              \partial_{a^2} \gamma_x & - \partial_{a^1} \gamma_x
      \end{bmatrix}
      \begin{bmatrix} 
            \partial_{a^1} \gamma_z \\ \partial_{a^2} \gamma_z
      \end{bmatrix} 
      = - \big( \det \na_{\! a} \vec{X}_t \big) \big[ \na_{\! a} \vec{X}_t \big]^{-1} \na_{\! a} \gamma_z = - n_z \cdot \big[ \na_{\! a} \vec{X}_t \big]^{-1} \na_{\! a} \gamma_z.
\end{equation*}
Finally, the appearance of the geometric factor $\sqrt{1 + (\na_{\! x}\eta)^2}$ results from \eqref{eq:lagrange_to_euler_normal_vector}. Indeed,
\begin{equation*}
      \det \tensor{g}(t,\vec{a}) = \big| \vect{n}(t,\vec{a}) \big|^2 = \big(n_z(t,\vec{a})\big)^2 \cdot \Big[ 1 + \Big(\na_{\! x}\eta\big(t,\vec{X}_t(\vec{a})\big)\Big)^2 \Big].
\end{equation*}

Making use of the same relations and following the same procedure, we get an equation for the evolution of $\xi(t,\vec{x})$,
\begin{align*}
      \partial_t\xi =&\, \partial_t\Big[ \psi\bigl(t,\vec{A}_t\bigr) \Big]
      = \partial_t\psi\bigl(t,\vec{A}_t\bigr) - \partial_t \vec{\gamma}(t,\vec{A}_t) \big[\partial_t\vec{X}_t\circ \vec{A}_t\big]^{-1} \cdot \na_{\! a}\psi\bigl(t,\vec{A}_t\bigr) \\
      =&\, -g \eta - \frac{1}{2}\cdot g^{jk} \partial_j \psi \partial_k \psi + \frac{1}{2} \frac{\big( \mathrm{G}[\vect{\gamma}]\psi \big)^2}{\det\,\tensor{g}_t} + v^j \partial_j\psi - \left( \frac{\mathrm{G}[\vect{\gamma}]\psi}{\det\,\tensor{g}_t} \begin{bmatrix} n_x \\ n_y \end{bmatrix} + v^j \begin{bmatrix} \tau_{j,x} \\ \tau_{j,y} \end{bmatrix}  \right) \cdot \big[ \na_{\! a} \vec{X}_t \big]^{-1} \cdot \na_{\! a} \psi \\
      =&\, -g\eta - \frac{1}{2} \frac{\bigl|\na_{\! x}\xi\bigr|^2}{1 + \bigl|\na_{\! x}\eta\bigr|^2} - \frac{\mathrm{G}[\eta]\xi}{1 + \bigl|\na_{\! x}\eta\bigr|^2}\, \na_{\! x}\eta \cdot \na_{\! x} \xi + \frac{1}{2} \frac{\big(\mathrm{G}[\eta]\xi\big)^2}{1 + \bigl|\na_{\! x}\eta\bigr|^2} + v^j \Big[ \partial_j\psi - \begin{bmatrix} \tau_{j,x} & \tau_{j,y} \end{bmatrix} \big[ \na_{\! a} \vec{X}_t \big]^{-1} \cdot \na_{\! a} \psi  \Big] \\
      =&\, - g\eta - \frac{1}{2} \bigl|\na_{\! x}\xi\bigr|^2 + \frac{1}{2}\cdot \frac{\bigl( \mathrm{G}[\eta]\xi + \na_{\! x}\eta \cdot \na_{\! x}\xi \bigr)^2}{1 + |\na_{\! x}\eta|^2},
\end{align*}
exactly the second equation in (\ref{eq:ww}). The third equality above is obtained making use of the following characterisation of the metric $\tensor{g}_t = \na_a\vect{\gamma} \cdot (\na_a\vect{\gamma})^\top$ in terms of $\na_a\vec{X}_t$,
\begin{equation*}
      \tensor{g}_t = \big( 1 + |\na_x \eta|^2 \big) \cdot \na_a\vec{X}_t \big[\na_a\vec{X}_t\big]^{\top}.
\end{equation*}
This concludes the proof of theorem \ref{thm:equivalence_ww_bw}.
\end{proof}

\vspace*{1em}

\remarkname{Graph parametrisation} One can readily verify that setting $\vect{\gamma}(t,\vec{a}) = \big[ \vec{a}, \eta(t,\vec{a}) \big]^\top$, so that $\vec{a}$ corresponds in fact to the horizontal cartesian variable $\vec{x}$, leads to the above result in a straightforward manner. This should be done carefully, however. Indeed, this peculiar choice of parametrisation is only preserved if the tangential velocity $\vect{v}$ prevents the horizontal part $\vec{\gamma}(t)$ of the parametrisation from varying with time, \textit{i.e.} choosing $\vect{v} = v^j\vect{\tau}_j$ solving
\begin{equation*}
      v = - \frac{\mathrm{G}[\vect{\gamma}]\psi}{\big| \partial_a \vect{\gamma} \big|} \frac{n_x}{\tau_x} 
      \quad\text{in 2D, and} 
      \quad v^1 \begin{bmatrix} \tau_{1,x} \\ \tau_{1,y} \end{bmatrix} 
      + v^{2} \begin{bmatrix} \tau_{2,x} \\ \tau_{2,y} \end{bmatrix} 
      = - \frac{\mathrm{G}[\vect{\gamma}]\psi}{\det \tensor{g}_t} \begin{bmatrix} n_x \\ n_y \end{bmatrix} \quad\text{in 3D.}
\end{equation*}
This can only be done if $n_z \neq 0$, meaning that the tangent lines defined by $\vect{\tau}(t,\vec{a})$ in 2D and the tangent planes spanned by linear combinations of $\vect{\tau}_1(t,\vec{a}) $ and $\vect{\tau}_2(t,\vec{a})$ in 3D, at time $t \geqslant 0$ and for all $\vec{a}\in\R^d$, are non-vertical. Using definition \ref{def:wave_breaking} below, this amounts to the absence of overhanging region. Theorem \ref{thm:equivalence_ww_bw} is a more general statement.\qed\\

\remark Theorem \ref{thm:equivalence_ww_bw} should hold for less regular solutions of the Breaking Waves equations \eqref{eq:bw} too. It also holds with surface tension too.\qed\\

A direct consequence of theorem \ref{thm:equivalence_ww_bw} is that if $\vec{\gamma}(t):\R^d\to\R^d$ is bijective, then equivalence between the Water Waves system \eqref{eq:ww} and the Breaking Waves equations \eqref{eq:bw} holds globally. This motivates the following mathematical definition of a breaking wave.\\

\begin{defiof}{Breaking Waves}\label{def:wave_breaking}
      Let $(\vect{\gamma},\psi)$ a smooth solution to \eqref{eq:bw}. This solution has \emph{broken} at time $t\geqslant 0$ if there exists $\vec{a}\in\R^d$ such that the tangent plane spanned by the vector(s) tangent to the free surface at this point is vertical, \textit{i.e.} $\det \na_{\! a} \vect{\gamma}(t,\vec{a}) = 0$ and theorem \ref{thm:equivalence_ww_bw} does not apply near this point.
\end{defiof}

\vspace*{1em}

With this definition, we conclude that as long as the solution $(\vect{\gamma},\psi)$ of \eqref{eq:bw} has not broken, equivalence between \eqref{eq:bw} and \eqref{eq:ww} holds. In fact, in that case, the latter is a mere rewriting of the former as they depict the same free surface $\Gamma_i(t)$ and velocity field $\vect{u} = \n\phi$. In full generality, the Breaking Waves equations studied here are extensions of \eqref{eq:ww} being able to describe the breaking phenomenon (with definition \ref{def:wave_breaking}), up to the reconnection of the free surface.\\

\section*{Conclusion}

In this work, we have rephrased Euler's free-surface system \eqref{eq:euler} in dimension $d+1$ as a set of geometric PDEs of dimension $d$, the Breaking Waves system \eqref{eq:bw}, and investigated some of their properties. Their derivation is similar to that of the Water Waves equations \eqref{eq:ww}, but since the moving boundary is here represented by a parametrised surface, we have effectively lifted one of the main limitation of this well-known system: its incapacity to describe overhanging waves.

These geometric equations involving $d+1$ space variables $\vect{\gamma}$ but only one momentum variable $\psi$, obtaining a non-degenerate Hamiltonian structure can only be achieved by adding $d$ more dummy unknowns. Surprisingly, these came as a consequence of the systematic treatment of the tangential velocity, enforced through a set of $d$ Lagrange multipliers $\vec{\lambda}$ while discussing a variational principle associated with \eqref{eq:bw}. Indeed, they provide the supplementary unknowns necessary to obtain the non-degenerate symplectic structure (Section \ref{sec:hamiltonian_total}) and it has been established, in theorem \ref{thm:lambda_zero_equiv_breaking_waves}, that these multipliers do not contribute to the dynamic of the system in the end. Artificially adding $d$ unknowns without relying on a Lagrange multiplier approach also led us to an alternative, and surely more convenient, Hamiltonian structure, the one presented in Section \ref{sec:hamiltonian_alternative}.

Finally, in Section \ref{sec:link_bw_ww} we proved that the usual Water Waves equations of Zakharov, Craig and Sulem correspond, in fact, to a peculiar choice of coordinates representing the free surface, only available in absence of wave breaking, in the sense of definition \ref{def:wave_breaking}.\\

Let us conclude with a few observations. First, notice that all the formula of Sections \ref{sec:variational_principle}, \ref{sec:hamiltonian_structure} and \ref{sec:link_bw_ww}, holding in two- and three-dimensional physical space, could, in principle, be extended to higher dimensions. We chose not to do so since computing the variational derivatives of Section \ref{subsubsec:func_deriv} whenever $d>2$ is quite cumbersome, mostly due to the intractable definition of the normal vector in such case.

Then, one should mention that other ways to represent the free surface exist. For instance, one could work with the components of the metric $\tensor{g}_t$ instead of the parametrisation $\vect{\gamma}$, as is commonly done in curvature flow theory \cite[see \textit{e.g.}][]{huisken_1984}. Whether the resulting reformulation of Euler's system \eqref{eq:euler} also enjoys a Hamiltonian structure remains an open problem.

Finally, we would like to stress that the major limitation of the model \eqref{eq:bw} discussed here is its failure to capture the behaviour of oceanic waves after the free surface's self-reconnection (the \textit{splash} singularity). This is due to the change of topology happening during such event. More generally speaking, the relevance of inviscid models during the post-reconnection stage of the evolution is unclear, given the turbulent nature of the flow. Thus, one needs to use the Navier-Stokes equations to accurately describe such flow.\\

\noindent\textbf{Acknowledgements.} The author would like to express his heartfelt gratitude to Catherine Sulem and Geoffrey Beck regarding the numerous discussions they had during the preparation of this work. Considerable progresses were achieved during the thematic program \say{Mathematical Developments in Geophysical Fluid Dynamics} that took place at l'Institut Henri Poincaré in Paris, France, April to July 2026. The author wishes to acknowledge its organisers Emmanuel Dormy, Christophe Lacave, Ludivine Oruba and Alexis Vasseur for putting together such a pleasant event and for their considerate support.\\

\noindent\textbf{Funding.} Most of this work has been carried out while the author was a postdoctoral fellow germane to the thematic program on \say{Shocks and Singularities: Nonlinear evolution equations in physical and life sciences} that was held at the \href{http://www.fields.utoronto.ca/}{Fields Institute for Research in Mathematical Sciences} in Toronto, Canada, during the Winter 2026 term.\\

\noindent\textbf{On the use of Artificial Intelligence.} With utmost sincerity the author declares that no LLM or any other AI-based algorithm has been used to carry out the research presented in this work, nor during its writing.

\printbibliography

\printaffil

\end{document}